\documentclass[a4paper,fleqn]{cas-sc}

\usepackage[numbers]{natbib}% numbered citations

\usepackage{graphicx}%
\usepackage{multirow}%
\usepackage{amsmath,amssymb,amsfonts}%
\usepackage{xcolor}%
\usepackage{textcomp}%
\usepackage{booktabs}%
\usepackage{bm}
\makeatletter
\@ifundefined{llbracket}{\@ifundefined{lBrack}{\newcommand{\llbracket}{\mathopen{[\![}}\newcommand{\rrbracket}{\mathclose{]\!]}}}{\newcommand{\llbracket}{\lBrack}\newcommand{\rrbracket}{\rBrack}}}{}
\makeatother
\usepackage{todonotes}
\usepackage[free-standing-units]{siunitx}
\usepackage{array}
\newcommand{\vol}{\mathrm{vol}}

\ExplSyntaxOn
\keys_define:nn { cas / fig } { unknown .code:n = \tl_set:Nx \l_fig_pos_tl { \l_keys_key_str } }
\keys_define:nn { cas / tbl } { unknown .code:n = \tl_set:Nx \l_tbl_pos_tl { \l_keys_key_str } }
\ExplSyntaxOff

\begin{document}
\let\WriteBookmarks\relax
\def\floatpagepagefraction{1}
\def\textpagefraction{.001}

\shorttitle{Accelerated thermomechanics of polycrystals with symmetry-aware machine learning}

\shortauthors{J. Schmid et al.}

\title[mode = title]{Accelerated thermomechanics of polycrystals with symmetry-aware machine learning}

\author[1,5]{Julian Schmid}
\cormark[1]
\ead{juschmid@mit.edu}
\credit{Conceptualization, Data curation, Formal analysis, Investigation, Methodology, Software, Validation, Visualization, Writing – original draft, Writing – review and editing}

\author[1,2,3,4]{Aaditya Rau}
\credit{Conceptualization, Data curation, Investigation, Methodology, Software, Writing – original draft, Writing – review and editing}

\author[1,5]{Teddy Koker}
\credit{Conceptualization, Methodology, Writing – review and editing}

\author[1,6]{Spencer Wyant}
\credit{Conceptualization, Data curation, Formal analysis, Investigation, Software, Validation, Visualization, Writing – original draft, Writing – review and editing}

\author[1,2,3,4]{Ra\'ul Radovitzky}
\credit{Funding acquisition, Project administration, Resources, Supervision, Writing – review and editing}

\author[1,2,5]{Tess Smidt}
\credit{Conceptualization, Funding acquisition, Project administration, Resources, Supervision, Writing – review and editing}

\author[1,2,6]{Ryley McConkey}
\credit{Conceptualization, Methodology, Project administration, Supervision, Writing – review and editing}

\affiliation[1]{organization={MIT Center for the Exascale Simulation of Coupled High Enthalpy Fluid-Solid Interactions, Massachusetts Institute of Technology}, city={Cambridge}, postcode={02139}, state={MA}, country={USA}}

\affiliation[2]{organization={MIT Center for Computational Science and Engineering, Massachusetts Institute of Technology}, city={Cambridge}, postcode={02139}, state={MA}, country={USA}}

\affiliation[3]{organization={Department of Aeronautics and Astronautics, Massachusetts Institute of Technology}, city={Cambridge}, postcode={02139}, state={MA}, country={USA}}

\affiliation[4]{organization={Institute for Soldier Nanotechnologies, Massachusetts Institute of Technology}, city={Cambridge}, postcode={02139}, state={MA}, country={USA}}

\affiliation[5]{organization={Department of Electrical Engineering and Computer Science, Massachusetts Institute of Technology}, city={Cambridge}, postcode={02139}, state={MA}, country={USA}}

\affiliation[6]{organization={Laboratory for Information and Decision Systems, Massachusetts Institute of Technology}, city={Cambridge}, postcode={02139}, state={MA}, country={USA}}

\cortext[1]{Corresponding author}

\begin{abstract}
Predicting the bulk thermomechanical response of polycrystalline ceramics is critical for engineering applications in high-temperature environments. The effective response of a polycrystal is influenced by the anisotropic elasticity and heat conduction within its grains, and the thermal resistance of its grain boundaries. Direct microstructure-resolving simulations of polycrystals are computationally expensive and do not provide a functional dependence of the response on the microstructure or applied loading. Motivated by these deficiencies, graph neural networks (GNN) have emerged as efficient surrogates for such simulations. However, existing GNN approaches do not exploit the symmetry of the constituent crystals, which must therefore be learned from the data at the expense of data efficiency. Further, there is no guarantee of invariance under the appropriate symmetry group. In this work, we propose and compare strategies for incorporating relevant symmetries into GNN surrogates of polycrystals through several inductive and observation biases. Using the variational principles of elasticity and heat conduction, we decompose the polycrystal response into contributions of the individual grains and grain boundaries, and use these as the predictive targets. We demonstrate our approach on cubic and hexagonal polycrystalline silicon carbide, a standard high-temperature ceramic. Models with symmetry as an inductive bias outperform those that learn it from data augmentation, particularly in the low-data regime. Though they are trained only on the local contributions, the surrogates recover the effective stiffness and conductivity tensors to within 1.5\% of direct simulation on average. Our framework makes it feasible to explore various tasks that would be prohibitively expensive with direct simulation.
\end{abstract}

\begin{highlights}
\item Variational principles split polycrystal response into grain and boundary terms

\item Surrogates trained on local terms recover homogenized stiffness and conductivity tensors

\item Built-in symmetry beats data augmentation, especially when training data are scarce

\item Surrogates run orders of magnitude faster than finite elements at comparable accuracy

\item Linear scaling enables large-scale polycrystal modeling, ensembles and inverse design

\end{highlights}
 

\maketitle

\section{Introduction}
\label{sec:introduction}

Multiphysics phenomena in polycrystalline solids are strongly affected by the presence and arrangement of grains and grain boundaries. Single-crystal properties are frequently anisotropic, and the grain boundary material has its own constitutive behavior. Together, they lead to an effective response that can depend on the geometric and topological properties of the microstructure. In particular, mesoscale features such as grain size, shape, and alignment have long been established as factors which affect the thermal~\cite{Crocombette2009,Nan1998}, mechanical~\cite{Ragan2026,Segurado2018,Kocks2000}, and electrical~\cite{Peng2024} properties of polycrystals. As a result, a longstanding goal of multiscale modeling has been to predict the effective, or \textit{homogenized}, properties of a polycrystal from its microstructural descriptors.

Classical efforts in homogenization include the seminal estimates of Voigt~\cite{Voigt1889} and Reuss~\cite{Reu1929} for mechanical response. These estimates assume that all grains share the same strain or the same stress, thereby providing upper and lower bounds on the aggregate response, respectively. These simple bounds have since been extended in the works by Hill~\cite{Hill1952} and Hashin and Shtrikman~\cite{Hashin1962}. For more general multiphysics constitutive behavior, similar results have been derived for thermal~\cite{Hashin1963,Nan1998}, electrical~\cite{Schulgasser1977,Landauer1978}, and mass transport~\cite{Hart1957,Levine1960} in polycrystals. However, these approximate bounds often utilize limiting assumptions on the intragranular fields (e.g.~constant stress within each grain) or on the grain geometry (e.g.~parallel grain boundaries). These assumptions can lead to inaccuracies in the predicted response~\cite{Lebensohn2007}, spurring efforts to develop high-fidelity simulations of polycrystals~\cite{Kuchnicki2008,Zhao2008,Lebensohn2012}. These simulations resolve the quantities of interest at the mesoscale. However, they do not provide a convenient functional dependence of the effective response on the input microstructure, geometry, or loading. Additionally, they are computationally expensive.

Machine learning methods have provided an effective strategy to relate microstructural features to the behavior of polycrystals~\cite{Rau2024,Frankel2020, Dai2021, Pagan2022, HuLatypov2024}. Recently, graph neural networks (GNNs)~\cite{Scarcelli2009, Gilmer2017} have gained prominence in the modeling of polycrystals, as they naturally encode the adjacency of grains in microstructures of arbitrary size and topology. GNNs have been used as the basis to obtain homogenized values of elastic and plastic properties~\cite{Hestroffer2023,Vlassis2020}, ionic conductivity~\cite{Dai2023,Peng2024}, and thermal conductivity~\cite{Jones2023}. They have also been used to predict the coupled thermomechanical response~\cite{Hao2026} and grain-level quantities such as stress and fatigue indicators~\cite{Sim2024,Zhai2025,Loiodice2026, Pagan2022}. Across these studies, three advantages of the graph representation repeatedly emerge. GNNs treat the interactions between neighboring grains explicitly, which mean-field descriptions average out~\cite{Dai2021,Pagan2022}. GNNs are far more compact than the voxelized microstructures required by convolutional networks, which reduces both data requirements and training cost~\cite{Hestroffer2023,Dai2023}. Lastly, GNNs trained on small volume elements can be applied to much larger ones~\cite{Sim2024}. However, most of these models encode the crystallographic orientation of each grain as raw angles, quaternions or rotated tensor components~\cite{Dai2021,Pagan2022,Hestroffer2023,HuLatypov2024}. As a result, the invariance of the response under a rigid rotation of the sample, and in most cases also the symmetry of the crystal lattice, is not built into the model. This invariance must instead be learned from data, typically through data augmentation, which increases the training cost~\cite{Ling2016,Brehmer2024} and provides only a ``soft constraint'' in terms of equivariance~\cite{Moskalev2023}.

Symmetry-aware machine learning has emerged as a technique to exactly satisfy equivariance by construction~\cite{Dornheim2023,Geiger2022, bronstein2021}. Broadly speaking, two strategies have been pursued in the literature. First, the inputs and outputs of a model can be constructed in an equivariant way, which allows generic hidden layer architectures to be used. For example, orientation-dependent inputs, such as vectors and tensors, can be expressed in terms of invariants or in a canonical reference frame~\cite{Ling2016, Kaba2022, Lippmann2025}. Another common technique is frame-averaging, where the output is averaged over a set of symmetry group elements such that any prediction automatically inherits the desired symmetry~\cite{Puny2021,Kaba2022,Duval2023}. In a second class of strategies, symmetry is embedded into every layer of the model~\cite{Thomas2018,Weiler2019,Geiger2022}. Such models take as inputs irreducible representations of the rotation group, i.e., scalars, vectors and higher-order tensors with a definite transformation behavior. These quantities are combined through tensor products, which map such features to features of the same kind. For instance, the tensor product of two vectors yields their scalar product, their cross product and a traceless symmetric tensor. Since every layer is equivariant in this way, so is the entire network, for any value of its weights. In the context of atomistic modeling, equivariant GNNs such as NequIP~\cite{Batzner2022} and MACE~\cite{Batatia2022} have been shown to outperform invariant models with up to three orders of magnitude fewer training data. This advantage comes from equivariant layers, which can carry geometric information such as vectors and tensors, not only invariant scalars.

For polycrystals, each of these ways of handling rotational symmetry has been used, but they have not been compared directly. Equivariant models are now routinely used to predict tensorial properties of single crystals from their atomic structure, e.g.~the full elasticity tensor learned from first-principles data~\cite{Wen2024}. Concurrent work applies a GNN with a rotation-equivariant layer to the thermal conductivity tensor of tungsten with grain boundaries~\cite{Saito2026}. At the mesoscale, all three routes discussed above (augmentation, invariant inputs and equivariant layers) have been applied to polycrystals. Hu and Latypov~\cite{HuLatypov2024} rotate the single-crystal property tensors of each grain into the lab frame, and train on rotated textures to capture the dependence on the sample direction. Sim et al.~\cite{Sim2024} describe the orientation through Schmid factors relative to the loading direction and obtain models with fewer parameters and faster training than with orientation-based inputs. Patel et al.~\cite{Patel2024} build the symmetry into an equivariant graph convolutional network for the homogenized elastoplastic response of polycrystals. However, to our knowledge, a controlled and direct comparison of these techniques in terms of accuracy, data efficiency and inference cost exists only for architected metamaterials~\cite{Grega2024,Hendriks2025}, not for polycrystals. In particular, we focus on the general problem of polycrystals with anisotropic grains. In this problem, the orientation of each grain is itself an input that rotates with the sample and is defined only up to the crystal point group. Moreover, existing models for this problem predict either effective properties of the sample or a single grain-level quantity, but not the contributions of individual grains and grain boundaries that sum to the effective response.

\begin{figure*}[!tbp]
\centering
\includegraphics[width=\textwidth]{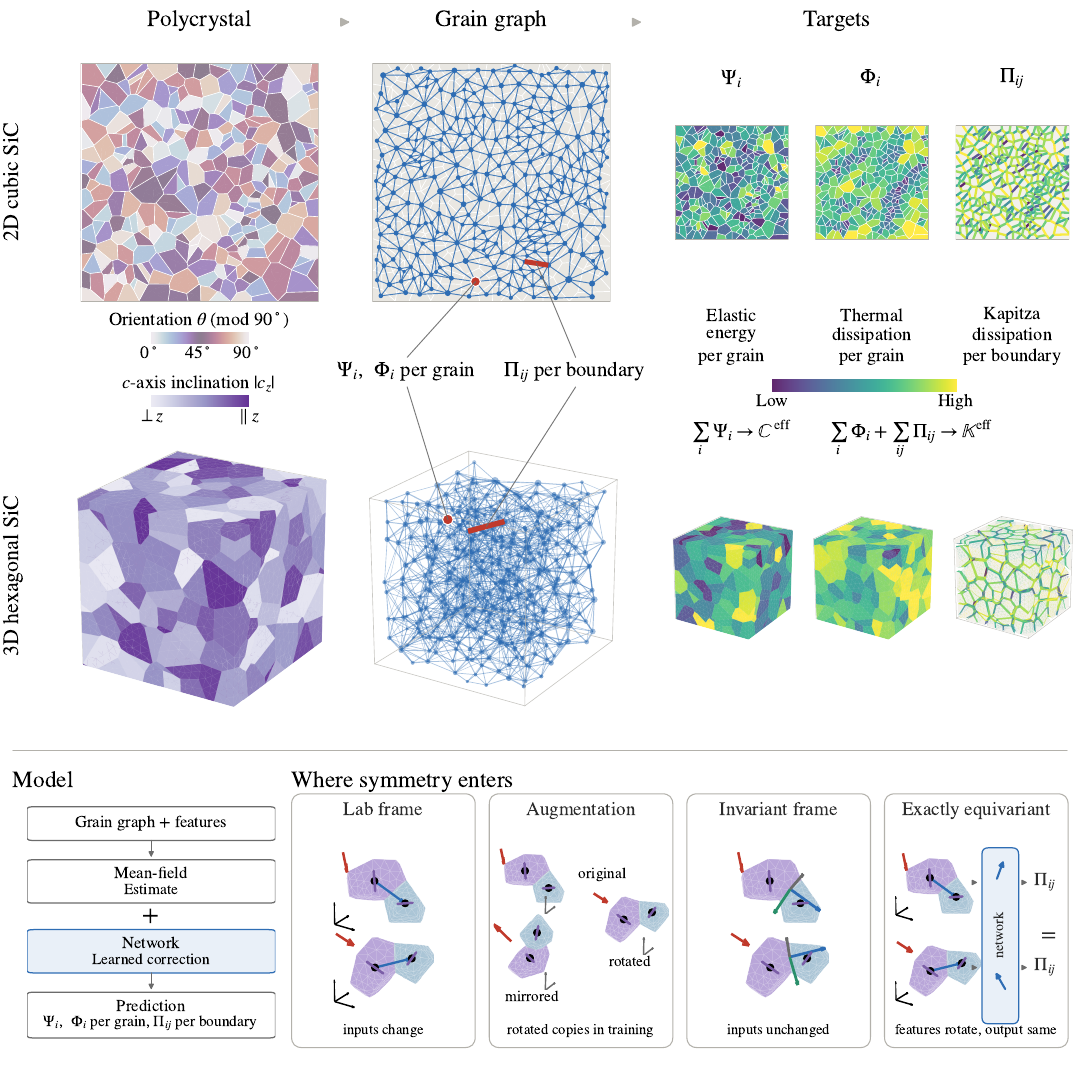}
\caption{Overview of the present work. Top: for two-dimensional cubic (3C) and three-dimensional hexagonal (6H) SiC, a polycrystal, its grain graph, and the three prediction targets: the elastic energy $\Psi_i$ and thermal dissipation $\Phi_i$ per grain and the Kapitza dissipation $\Pi_{ij}$ per grain boundary, which sum to the homogenized stiffness and conductivity. Bottom: the surrogate predicts a correction to a mean-field estimate, and the four input representations compared in this work differ in how the crystal orientation enters the network.}
\label{fig:overview}
\end{figure*}

We explore various techniques for embedding crystal symmetry into surrogate models of polycrystals, as summarized in Fig.~\ref{fig:overview}. We exploit the variational structure of the thermomechanical boundary-value problem to decompose the elastic energy and the thermal dissipation into contributions from the individual grains and grain boundaries. This decomposition is naturally amenable to a graph description. The sums of the individual contributions act as a potential for the homogenized thermomechanical response, and thus serve as prediction targets of the surrogate models.

As an example, we select silicon carbide (SiC), a structural ceramic whose combination of high stiffness, high thermal conductivity and low thermal expansion has made it a candidate material for a range of high-temperature applications. These include thermal protection systems for hypersonic flight and atmospheric entry~\cite{Fahrenholtz2014}, hot-section components of gas turbines~\cite{Naslain2004,Padture2016}, and structural components in nuclear reactors~\cite{Naslain2004}. In these applications, components are exposed to extreme temperature gradients that induce thermal stresses. Predicting the performance of materials under these operating conditions requires modeling both the thermal and mechanical properties simultaneously. The resistance of a ceramic to thermal shock, for example, increases with its strength and thermal conductivity and decreases with its stiffness and thermal expansion~\cite{Hasselman1969}. In polycrystalline ceramics, properties such as the thermal conductivity are further reduced by the interfacial (Kapitza) resistance at the grain boundaries~\cite{Nan1998,Crocombette2009,Zimmermann2008}. For ZrB$_2$, another ultra-high-temperature ceramic, finite-element models that resolve the grain-boundary network capture this reduction significantly more accurately than simple analytical estimates~\cite{Lawson2012}. We use the fact that SiC exists in both cubic (3C) and hexagonal (e.g.~6H) polytypes to explore how crystal symmetry and spatial dimensionality affect our results. Specifically, we use two systems: two-dimensional polycrystals of cubic SiC and three-dimensional polycrystals of hexagonal SiC. For both systems, we train the same GNN with the same procedure on lab-frame inputs, on the same inputs with data augmentation, and on invariant features expressed in physical frames defined by the loading and the grain-boundary geometry. We complement these with one model that is exactly equivariant by construction. All models are evaluated against a mean-field baseline in terms of accuracy, data efficiency and inference cost.

We find that embedding symmetry into a model is preferable to learning it from data in terms of data-efficiency and accuracy. In particular, the benefits of equivariance are largest in the low-data regime. Even though the surrogates are trained only on the contributions of individual grains and grain boundaries, the effective bulk stiffness and conductivity tensors recovered from them agree with finite-element references to within 1.5\% on average. On one CPU thread, the surrogates solve the whole thermal and mechanical problem one to three orders of magnitude faster than the finite-element solver. The gap widens with the number of grains, due to the better scaling of the surrogate model. On a GPU, the speedup exceeds that of a CPU by an order of magnitude at the largest samples. This speedup makes it feasible to explore tasks that would be prohibitively expensive with direct simulation.

This paper is organized as follows. Section~\ref{sec:methodology} describes the thermomechanical boundary-value problem and the dataset generation (Sec.~\ref{sec:setup}), the graph representation (Sec.~\ref{sec:graph}), the mean-field baseline (Sec.~\ref{sec:methods-meanfield}), the input features and the invariant frames (Sec.~\ref{sec:features}), the network architectures and training procedure (Sec.~\ref{sec:models}), and the evaluation metrics (Sec.~\ref{sec:metrics}). Section~\ref{sec:results} presents the results for the two-dimensional cubic case (Sec.~\ref{sec:results-cubic}) and the three-dimensional hexagonal case (Sec.~\ref{sec:results-hex}), followed by a discussion (Sec.~\ref{sec:discussion}). Section~\ref{sec:conclusion} concludes. Appendix~\ref{app:features} gives the feature sets and Appendix~\ref{app:models} the model and training details. The full result tables are in the supplementary material.

\section{Methodology}
\label{sec:methodology}

For both the two-dimensional cubic and the three-dimensional hexagonal SiC case, we fix the dataset, the graph representation, the mean-field baseline, the training procedure and the evaluation metrics, and vary only how the symmetry of the problem is treated.

\subsection{Problem setup and dataset generation}
\label{sec:setup}

In this section we describe the physics-based model of polycrystal thermoelasticity used to generate the training data, and the decomposition of its response into grain and grain-boundary contributions that the surrogate models of Sections~\ref{sec:graph}--\ref{sec:metrics} predict.

\subsubsection{Governing equations}
\label{sec:gov}

In the absence of body forces and internal heat sources, the steady-state balances of linear momentum and energy are
\begin{equation}\label{eq:balance_laws}
\begin{aligned}
\nabla \cdot \bm{\sigma} &= \bm{0},\\
-\nabla \cdot \mathbf{q} &= 0,
\end{aligned}
\end{equation}
where $\bm{\sigma}$ is the Cauchy stress tensor and $\mathbf{q}$ is the heat flux vector. We adopt the following constitutive relations that describe anisotropic elasticity, thermal expansion, and heat conduction:
\begin{equation}\label{eq:constitutive_relations}
\begin{aligned}
\bm{\sigma} &= \mathbb{C}\left[\mathbf{E}-\mathbb{A}(\theta-\theta_0)\right],\\
\mathbf{q} &= -\mathbb{K}\nabla\theta,
\end{aligned}
\end{equation}
where $\theta_0$ is a reference temperature and $\mathbb{C}$, $\mathbb{A}$, and $\mathbb{K}$ are the elastic stiffness, thermal expansion, and thermal conductivity tensors, respectively. For the current problem, these tensors are taken to be constant within each grain. We choose linear elasticity and linear heat conduction so that the symmetry-aware surrogate models can be compared to the closed-form mean-field estimates derived in Section~\ref{sec:methods-meanfield}.
% RM December 11: rewrote the last sentence.

The grain boundaries also have an interfacial, or Kapitza, resistance, caused for example by impurities or segregated species~\cite{Crocombette2009}. The normal heat flux is therefore related to the temperature jump across the boundary by
\begin{equation}\label{eq:kapitza}
\mathbf{q}\cdot\mathbf{N} = \mathcal{C}_K\llbracket\theta\rrbracket,
\quad
\llbracket\theta\rrbracket := \theta^+-\theta^-,
\end{equation}
where $\mathbf{N}$ is the interface normal and $\mathcal{C}_K$ is the thermal interface conductance. Here, we take $\mathcal{C}_K$ to be constant for all grain boundaries, i.e.~independent of the grain boundary structure or character. We make this choice for simplicity, although more complicated forms of $\mathcal{C}_K$ depending on crystallographic information, e.g.~misorientation, could be considered.
% RM December 11: grammar of the sentence before Eq. (3).

We consider affine Dirichlet boundary conditions,
\begin{equation}\label{eq:bcs}
\mathbf{u}(\mathbf{x})=\bar{\mathbf{E}}\mathbf{x},
\qquad
\theta(\mathbf{x})=\bar{\mathbf{g}}\cdot\mathbf{x},
\qquad \mathbf{x}\in\partial\Omega,
\end{equation}
where $\bar{\mathbf{E}}$ and $\bar{\mathbf{g}}$ denote the prescribed macroscopic strain and temperature gradient. The microscopic fields $\mathbf{u}(\mathbf{x})$ and $\theta(\mathbf{x})$ inside the domain are nonetheless heterogeneous, because the material properties and crystal orientation vary from grain to grain.
% RM December 11: cut "It bears emphasis that".

It is well-established that the mechanical and thermal boundary-value problems are associated with stationary points of the following functionals:
\begin{equation}\label{eq:functionals}
\begin{aligned}
\mathcal{J}_\text{mech}[\mathbf{u}(\mathbf{x});\Delta \theta] &= \int_\Omega \psi\left(\nabla \mathbf{u}(\mathbf{x}); \Delta \theta\right) dV,\\
\mathcal{J}_\text{heat}\left[\theta(\mathbf{x})\right] &= \int_\Omega \phi\left(\nabla \theta(\mathbf{x})\right) dV
+\int_{\Gamma_\text{GB}}\varpi(\theta(\mathbf{x})) dS,
\end{aligned}
\end{equation}
where
\begin{equation}\label{eq:potentials}
\begin{aligned}
\psi\left(\mathbf{E};\Delta \theta\right) &= \frac{1}{2}\mathbf{E}:\mathbb{C}[\mathbf{E}]
-\mathbf{E}:\mathbb{C}[\mathbb{A}]\Delta\theta,\\
\phi\left(\mathbf{g}\right) &= \frac{1}{2}\mathbf{g}\cdot\mathbb{K}\mathbf{g},
\end{aligned}
\end{equation}
are the bulk elastic energy and thermal dissipation, and 
\begin{equation}\label{eq:interface_dissipation}
    \begin{aligned}
        \varpi(\theta) = \frac{1}{2} \mathcal{C}_K \llbracket \theta\rrbracket^2
    \end{aligned}
\end{equation}
is the interfacial dissipation associated with the Kapitza resistance at grain boundaries. 

For the purposes of homogenization, the variational principles~\eqref{eq:functionals} provide a means of computing the effective stiffness, stress–temperature modulus, and thermal conductivity tensors. For a prescribed set of boundary conditions $\bar{\mathbf{E}}$ and $\bar{\mathbf{g}}$, the mesoscale fields are determined by solving the corresponding equilibrium problem, which is equivalent to minimization of the associated functional. We denote the resulting mesoscale fields by $\mathbf{u}^*(\bar{\mathbf{E}})$ and $\theta^*(\bar{\mathbf{g}})$, respectively, and define the equilibrated functionals
\begin{equation}
\begin{aligned}
\mathcal{J}_\text{mech}^*(\bar{\mathbf{E}})
&:= \min_{\mathbf{u}\,:\,\mathbf{u}|_{\partial\Omega}=\bar{\mathbf{E}}\mathbf{x}}
\mathcal{J}_\text{mech}[\mathbf{u}],\\
\mathcal{J}_\text{heat}^*(\bar{\mathbf{g}})
&:= \min_{\theta\,:\,\theta|_{\partial\Omega}=\bar{\mathbf{g}}\cdot\mathbf{x}}
\mathcal{J}_\text{heat}[\theta].
\end{aligned}
\label{eq:equilibrated_functionals}
\end{equation}
These equilibrated values are functions of the macroscopic loadings \textit{only}. In contrast, the original functionals depend on the microstructure-resolved temperature and displacement fields.
% RM December 11: eq:partitioned_funcs -> eq:functionals in the paragraph above; cut "It is important to note" and "in contradistinction from".

The effective properties follow by matching the equilibrated energies to those of homogeneous materials subjected to the same macroscopic loading. The elastic energy of the equivalent homogeneous material is 
\begin{equation}\label{eq:homo_mech}
\mathcal{J}_\text{mech}^\text{eff}
=
\vol\left(\Omega\right)\left(\frac{1}{2}
\bar{\mathbf{E}}:\mathbb{C}^\text{eff}[\bar{\mathbf{E}}] + \bar{\mathbf{E}}:\mathbb{M}^\text{eff}\Delta \theta\right) ,
\end{equation}
where $\mathbb{C}^\text{eff}, \mathbb{M}^\text{eff}$ denote the effective stiffness and stress-temperature modulus~\cite{Anand2020} respectively. We then assume that the energy of the idealized homogeneous material is equivalent to that of the equilibrated polycrystal, i.e.
\begin{align*}
    \mathcal{J}^\text{eff}_\text{mech}\left(\bar{\mathbf{E}};\Delta \theta\right) = \mathcal{J}^*_\text{mech}\left(\bar{\mathbf{E}};\Delta \theta\right).
\end{align*}
This equivalence gives a way to compute the effective properties of the polycrystal.
% RM December 11: E -> bar E on the left of the equation above; "furnishes a means" -> "gives a way".
 For example, it is easy to see that
\begin{equation}\label{eq:ceff}
\mathbb{C}^\text{eff}
=
\frac{1}{\vol(\Omega)}
\frac{\partial^2\mathcal{J}_\text{mech}^*}
{\partial\bar{\mathbf{E}}^2}.
\end{equation}
Similarly, for heat conduction, we assume that $\mathcal{J}^\text{eff}_\text{heat}(\bar{\mathbf{g}}) = \mathcal{J}^*_\text{heat}(\mathbf{\bar{g}})$, and the effective conductivity is obtained from
\begin{equation}\label{eq:keff}
\mathbb{K}^\text{eff}
=
\frac{1}{\vol(\Omega)}
\frac{\partial^2\mathcal{J}_\text{heat}^*}
{\partial\bar{\mathbf{g}}^2}.
\end{equation}

Furthermore, these variational functionals naturally define a graph whose nodes correspond to grains and whose edges correspond to shared grain boundaries. Partitioning the domain into disjoint grain volumes $\Omega_i$ and interfaces $\Gamma_{ij}$ decomposes the variational quantities as follows:
\begin{equation}\label{eq:partitioned_funcs}
\begin{aligned}
\mathcal{J}_\text{mech}
&= \sum_{i=1}^{N_g}
\underbrace{\int_{\Omega_i}\psi dV}_{\Psi_i},\\
\mathcal{J}_\text{heat}
&= \sum_{i=1}^{N_g}
\underbrace{\int_{\Omega_i}\phi dV}_{\Phi_i}
+\sum_{i,j}
\underbrace{\int_{\Gamma_{ij}}\varpi dS}_{\Pi_{ij}}.
\end{aligned}
\end{equation}
Thus, $\Psi_i$ and $\Phi_i$ define grain-level node quantities, while $\Pi_{ij}$ defines a grain-boundary edge quantity. The relations~\eqref{eq:ceff}--\eqref{eq:keff} provide a means to evaluate the effective properties of the polycrystal given the functions $\mathcal{J}^*_\text{mech}(\bar{\mathbf{E}};\Delta \theta)$ and $\mathcal{J}^*_\text{heat}(\bar{\mathbf{g}})$.
% RM December 11: dropped the second "thus".

\subsubsection{Data generation and solution workflow}
\label{sec:dataset}

Each sample is generated from a random seed using Neper~\cite{Quey2011} and Gmsh~\cite{Geuzaine2009}. The representative volume element is a square of side $L=\si{10}{\um}$ in two dimensions and a cube of the same edge length in three dimensions. A Voronoi tessellation containing $N_g$ grains is generated; in three dimensions it is additionally regularized to remove anomalously short edges and faces before meshing. Each grain is assigned an independent random crystal orientation, used consistently in both the mechanical and thermal stages. In two dimensions the orientation is a single rotation angle about the $[001]$ axis, drawn uniformly from $[0,\pi]$. In three dimensions, orientations are sampled Haar-uniformly over $SO(3)$. To do so, we draw four independent Gaussian variates and normalize them to obtain a uniformly distributed quaternion, which is mapped to a rotation.

In three dimensions, the mechanical boundary value problem is discretized with continuous Galerkin elements, enforcing displacement continuity across grain boundaries. The thermal problem uses discontinuous Galerkin elements, so that the internal interfaces required by~\eqref{eq:kapitza} are represented explicitly. Quadratic elements are used in both stages.
% RM December 11: split the orientation-sampling sentence.

Following the staggered homogenization procedure of Temizer and Wriggers~\citep{Temizer2011}, the mechanical problem is first solved at the prescribed uniform temperature $\Delta\theta$, followed independently by the heat-conduction problem under the prescribed macroscopic temperature gradient $\bar{\mathbf{g}}$. This ordering prevents the homogenized elastic potential from acquiring a spurious dependence on $\bar{\mathbf{g}}$, which would violate the thermodynamic consistency of the macroscopic elastic potential~\cite{Gurtin2010}. For the present constitutive assumptions, $\mathbb{C}$ and $\mathbb{K}$ are temperature-independent and the heat flux contains no mechanical contribution, so the two stages are uncoupled and the staggered procedure is exact.

For each sample, the components of $\bar{\mathbf{E}}$ are sampled independently and uniformly from $\left[-10^{-4},10^{-4}\right]$, $\Delta\theta$ from $\left[-50,50\right]$~\si{\kelvin}, and the components of $\bar{\mathbf{g}}$ from $\left[-1,1\right]$~\si{\kelvin\per\metre}. The grain count is sampled uniformly from $\{10,\ldots,300\}$ in two dimensions and $\{50,\ldots,400\}$ in three dimensions. The two-dimensional and three-dimensional campaigns contain 49,418 and 9,987 samples, respectively. The solution fields are then used to compute the node- and edge-level quantities in~\eqref{eq:partitioned_funcs}.
% RM December 11: LaTeX: set braces; 49,418 out of math mode.

\begin{table}[hbtp]
    \centering
    \caption{Constitutive parameters of silicon carbide used for the cubic and hexagonal cases. The cubic crystal is isotropic in its thermal expansion and conductivity; for the hexagonal crystal, $\perp$ and $\parallel$ refer to the basal plane and the $c$-axis.}
    \label{tab:hexprops}
    \begin{tabular}{l c c c}
        \toprule
        Parameter & Units & Cubic & Hexagonal \\
        \midrule
        $C_{11}$  & \si{\giga\pascal} & 395 & 501 \\
        $C_{12}$  &                  & 57.8 & 111 \\
        $C_{13}$  &                  & $=C_{12}$ & 52 \\
        $C_{33}$  &                  & $=C_{11}$ & 553 \\
        $C_{44}$  &                  & 236 & 163 \\
        $C_{66}$  &                  & $=C_{44}$ & $\left(C_{11}-C_{12}\right)/2=195$ \\
        $\alpha_{\perp}$ & \si{\per\kelvin} & \num{4.0e-6} & \num{3.27e-6} \\
        $\alpha_{\parallel}$ &            & \num{4.0e-6} & \num{3.18e-6} \\
        $k_{\perp}$ & \si{\watt\per\metre\per\kelvin} & 320 & 390 \\
        $k_{\parallel}$ &                & 320 & 273 \\
        $\mathcal{C}_K$ & \si{\watt\per\square\metre\per\kelvin} & \num{2.5e8} & \num{2.5e8} \\
        $\theta_0$ & \si{\kelvin} & 0 & 0 \\
        \bottomrule
    \end{tabular}
\end{table}

\subsection{Graph representation}
\label{sec:graph}
The decomposition~\eqref{eq:partitioned_funcs} associates each polycrystal with a graph
\begin{equation}\label{eq:graph}
\begin{gathered}
\mathcal{G}=(\mathcal{V},\mathcal{E}),\qquad \mathcal{V}=\{1,\dots,N_g\},\qquad\mathcal{E}=\{(i,j): \Gamma_{ij}\neq\emptyset\},
\end{gathered}
\end{equation}
whose nodes are the grains and whose edges are the grain boundaries. The surrogate models operate on this graph. Each node carries a feature vector $\mathbf{f}_i$, each edge a feature vector $\mathbf{f}_{ij}$, and the applied loading enters through global features $\mathbf{f}_{\mathcal{G}}$. A surrogate for the per-grain targets is then a map
\begin{equation}\label{eq:surrogate-map}
\bigl(\mathcal{G},\{\mathbf{f}_i\},\{\mathbf{f}_{ij}\},\mathbf{f}_{\mathcal{G}}\bigr)\;\mapsto\;\{\hat{y}_i\}_{i\in\mathcal{V}},\qquad y_i\in\{\Psi_i,\Phi_i\},
\end{equation}
and analogously $\{\hat{y}_{ij}\}_{(i,j)\in\mathcal{E}}$ with $y_{ij}=\Pi_{ij}$ for the per-boundary target.

The mean-field estimates of Section~\ref{sec:methods-meanfield} and the node and edge features of Section~\ref{sec:features} are built from the following geometry-based quantities and from the direction of the temperature gradient. With $\mathbf{r}_i$ the centroid of grain $i$,
\begin{equation}\label{eq:geometry}
\begin{gathered}
|\Omega_i|=\vol(\Omega_i),\qquad |\Gamma_{ij}|=\vol(\Gamma_{ij}),\qquad
\hat{\mathbf{u}}_{ij}=\frac{\mathbf{r}_j-\mathbf{r}_i}{|\mathbf{r}_j-\mathbf{r}_i|},\qquad \hat{\mathbf{g}}=\frac{\bar{\mathbf{g}}}{|\bar{\mathbf{g}}|}
\end{gathered}
\end{equation}
denote the size of a grain (area in two dimensions, volume in three), the size of a boundary (length or area), the unit vector between the centroids of two neighboring grains, and the direction of the macroscopic temperature gradient; $\hat{\mathbf{n}}_{ij}$ is the unit normal of the boundary $\Gamma_{ij}$.

\subsection{Mean-field baseline}
\label{sec:methods-meanfield}

Most of the variation of the targets follows from the size of the grain or boundary and the magnitude of the loading, which a closed-form mean-field estimate captures. We therefore train the networks on the residual with respect to this estimate ($\Delta$-learning~\cite{Ramakrishnan2015}), so they only learn the deviation caused by the microstructure, and a network with zero output reproduces the estimate. The mean-field estimate is also the baseline against which the surrogates are compared in Section~\ref{sec:results}. This mean-field estimate alone reaches a pooled coefficient of determination of 0.91 to 0.995 for the per-grain targets and 0.67 to 0.77 for the per-boundary target (Tables~S1 and~S2).

The estimates follow from the assumption that the affine fields of the boundary conditions~\eqref{eq:bcs} hold not only on the domain boundary but in every grain. This uniform-field assumption is the one behind the Voigt estimate~\cite{Voigt1889}. Inserting them into the potentials~\eqref{eq:potentials} gives the dissipation of a grain and of a boundary,
\begin{equation}\label{eq:mf-dissip}
\Phi_i^{\mathrm{mf}} = \tfrac{1}{2}\,|\Omega_i|\,\bar{\mathbf{g}}\cdot\mathbb{K}_i\bar{\mathbf{g}},
\qquad
\Pi_{ij}^{\mathrm{mf}} = \frac{\kappa^2}{2\,\mathcal{C}_K}\,|\Gamma_{ij}|\,(\bar{\mathbf{g}}\cdot\hat{\mathbf{n}}_{ij})^2,
\end{equation}
where the second expression follows from the Kapitza condition~\eqref{eq:kapitza} and~\eqref{eq:interface_dissipation} with the affine normal flux $-\kappa\,\bar{\mathbf{g}}\cdot\hat{\mathbf{n}}_{ij}$. Here, $\kappa$ is the isotropic conductivity of the cubic crystal. In the hexagonal case, no single $\kappa$ exists, and the prefactor is absorbed into the fitted constant $\beta_0$ of Eq.~\eqref{eq:mf-log}. For the elastic energy, the orientation average of the single-crystal energy density is an isotropic quadratic form in the loading, which we approximate by two of its terms,
\begin{equation}\label{eq:mf-energy}
\Psi_i^{\mathrm{mf}} = a_0 + |\Omega_i|\left(a_1\,\Delta\theta\,\operatorname{tr}\bar{\mathbf{E}} + a_2\,|\bar{\mathbf{E}}|^2\right),
\end{equation}
with coefficients $a_0$, $a_1$ and $a_2$ fitted to the training data. We average the energy over orientations so that, in a similar manner to the dissipation estimates, it does not depend on the grain orientation.

The thermal targets are positive and span several orders of magnitude, so we formulate their estimates in logarithmic space. The networks are trained in the same space (Section~\ref{sec:models-training}). In logarithmic space the products in~\eqref{eq:mf-dissip} become sums. The affine assumption fixes the coefficient of every logarithmic term to one and collects the prefactors, such as $\kappa^2/(2\,\mathcal{C}_K)$, in an additive constant. Since the actual fields are not affine, these values are only approximate. We therefore keep the structure of the sum but fit its coefficients and constant to the training data, as for the energy estimate~\eqref{eq:mf-energy},
\begin{equation}\label{eq:mf-log}
\begin{aligned}
\log\Phi_i^{\mathrm{mf}} &\approx \alpha_0 + \alpha_1\log|\Omega_i| + \alpha_2\log|\bar{\mathbf{g}}|^2,\\
\log\Pi_{ij}^{\mathrm{mf}} &\approx \beta_0 + \beta_1\log|\Gamma_{ij}| + \beta_2\log|\bar{\mathbf{g}}|^2 + \beta_3\log(\hat{\mathbf{g}}\cdot\hat{\mathbf{n}}_{ij})^2,
\end{aligned}
\end{equation}
and fit them by least squares on the training data. Likewise, the orientation-dependent conductivity in $\Phi_i^{\mathrm{mf}}$ is absorbed into $\alpha_0$ in the hexagonal case, so that the baseline does not depend on the grain orientation. The elastic energy can take either sign because of its thermoelastic term, which rules out a logarithm. Equation~\eqref{eq:mf-energy} is therefore fitted in linear space.

\subsection{Input features}
\label{sec:features}

The feature vectors $\mathbf{f}_i$, $\mathbf{f}_{ij}$ and $\mathbf{f}_{\mathcal{G}}$ of Section~\ref{sec:graph} are built from the loading and from geometry-based quantities, some defined in Section~\ref{sec:graph} and the rest in Appendix~\ref{app:features}. We choose these features, motivated by the physical problem of Section~\ref{sec:gov}, in two groups. The first group contains the quantities that the mean-field estimates of Section~\ref{sec:methods-meanfield} are built from. The second describes the local environment of each grain, which those estimates cannot capture. This second group determines how the actual fields deviate from the affine ones. It contains the size and connectivity of a grain relative to its surroundings, its perimeter, the distance, direction and size contrast between neighboring grains, and the proximity to the domain boundary. Table~\ref{tab:features-shared} lists the resulting node, edge and global features. Grain sizes and boundary areas vary over orders of magnitude, so they enter logarithmically.

\begin{table*}[tbp]
\centering
\caption{Geometry-based and loading features, shared by all input representations. Orientation features depend on the representation and are given in Section~\ref{sec:features-frames}. Complete per-target feature lists are in Appendix~\ref{app:features}.}
\label{tab:features-shared}
\footnotesize
\begin{tabular}{@{}llp{0.42\textwidth}@{}}
\toprule
Level & Features & Role \\
\midrule
Node (grain $i$)
 & $\log|\Omega_i|$ & Grain volume, which scales the bulk contributions in~\eqref{eq:mf-dissip}, \eqref{eq:mf-energy} \\
 & $|\Omega_i|/\langle|\Omega|\rangle$, number of neighbors & Size and connectivity relative to the local environment \\
 & $\log P_i$, \ $\ell_i/P_i$ & Boundary geometry of the grain; proximity to the domain boundary \\
\midrule
Edge (boundary $ij$)
 & $\log|\Gamma_{ij}|$ & Interface area, which scales the Kapitza contribution in~\eqref{eq:mf-dissip} \\
 & $\hat{\mathbf{n}}_{ij}$ & Boundary orientation, which sets the normal flux through $\bar{\mathbf{g}}\cdot\hat{\mathbf{n}}_{ij}$ \\
 & $\log L_{ij}$, $\log(|\Omega_j|/|\Omega_i|)$, $\hat{\mathbf{u}}_{ij}$ & Centroid distance, size contrast and direction of the grain pair \\
\midrule
Global
 & $\bar{\mathbf{E}}$, $\Delta\theta$, $\bar{\mathbf{g}}$, $N_g$ & Applied loading; number of grains \\
\bottomrule
\end{tabular}
\end{table*}

\subsubsection{Orientation features}
\label{sec:features-frames}

The features of Table~\ref{tab:features-shared} do not yet describe the crystal orientation of the grains. The orientation encoding has to respect the symmetry of the crystal lattice, since orientations that differ by a lattice symmetry describe the same grain. We build this into the orientation features of all models. In addition, the targets do not change when the sample is rotated or reflected together with its loading. The strategies compared in this work differ in how they treat this second symmetry, which leads to the two input representations described next, the lab frame and the invariant frame.

\paragraph{Crystal symmetry:} The orientation features are chosen such that orientations related by a symmetry of the crystal lattice give identical inputs. This symmetry is therefore exact in every model, independent of how the frame symmetry is treated. A cubic crystal rotated in-plane by $90^\circ$ is indistinguishable from the original, so we encode the in-plane angle $\phi_i$ of a cubic grain as $(\cos4\phi_i,\sin4\phi_i)$, the lowest harmonics with period $90^\circ$. A hexagonal crystal is transversely isotropic about its $c$-axis $\mathbf{c}_i$ and unchanged when that axis is reversed, so we encode the axis as $\mathbf{M}_i=\mathbf{c}_i\otimes\mathbf{c}_i$, which is independent of the sign of $\mathbf{c}_i$. The cubic conductivity is isotropic, so the two-dimensional thermal targets do not depend on orientation and these models receive no orientation input.

\paragraph{Lab frame:} In the lab frame, all vectors and tensors are passed to the network as Cartesian components in the fixed basis of the simulation domain. These are the directions $\hat{\mathbf{u}}_{ij}$ and $\hat{\mathbf{n}}_{ij}$, the loading $\bar{\mathbf{g}}$ or $\bar{\mathbf{E}}$, and the orientation features $\mathbf{M}_i$ or $(\cos4\phi_i,\sin4\phi_i)$. The problem can be reconstructed from these features, so no information is lost. However, every component changes when the sample is rotated together with its loading, while the targets remain the same. A network trained on these inputs has to learn this invariance from data. The lab-frame and the augmented models both use this representation. They differ only in that the augmented model sees each training sample under a new random rotation and reflection in every epoch (Section~\ref{sec:models-training}).

\begin{figure*}[!tbp]
\centering
\includegraphics[width=\textwidth]{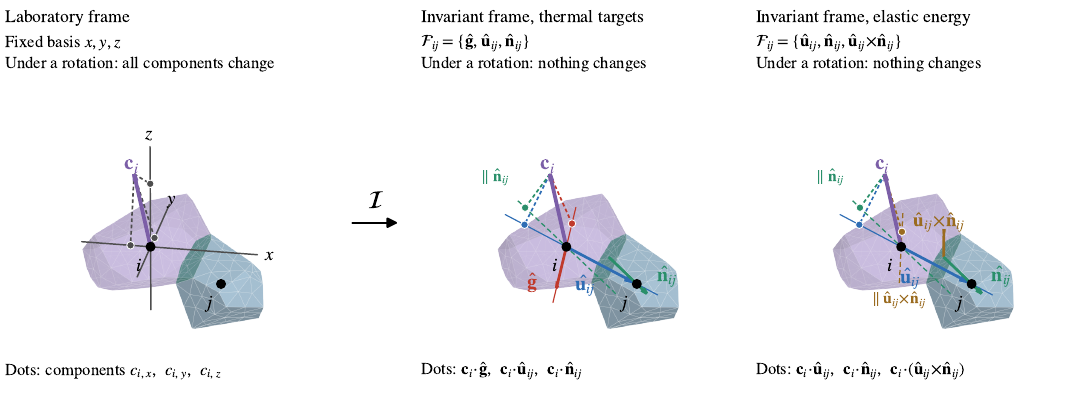}
\caption{The map $\mathcal{I}$ on one grain boundary $ij$ of the three-dimensional sample of Fig.~\ref{fig:overview}, shown for the $c$-axis $\mathbf{c}_i$ of grain $i$. In the lab frame, $\mathbf{c}_i$ is described by its components along the fixed axes $x,y,z$; in the invariant frame, by its projections onto the reference directions $\mathcal{F}_{ij}$ attached to the boundary (green). A rotation of sample and loading changes the Cartesian components and leaves the projections unchanged.}
\label{fig:invframe}
\end{figure*}

\paragraph{Invariant frame:} In the invariant frame, a fixed map $\mathcal{I}$ replaces the Cartesian components of the lab-frame features by quantities that are unchanged by a rotation of the sample. $\mathcal{I}$ acts on the features of each grain and boundary, and its output is the input of the invariant-frame model in Eq.~\eqref{eq:strat-inv}. A classical result of invariant theory states that every rotation-invariant function of a set of vectors and symmetric tensors can be expressed through their scalar contractions, such as $\mathbf{v}\cdot\mathbf{w}$ and $\mathbf{v}\cdot\mathbf{M}\mathbf{w}$, and, if reflections are excluded, their triple products~\cite{Spencer1971,Villar2021}. We therefore contract $\mathbf{M}_i$, $\mathbf{M}_j$ and the loading with three reference directions defined on each grain boundary, which we denote by $\mathcal{F}_{ij}$ (Fig.~\ref{fig:invframe}). For the thermal targets, the direction $\hat{\mathbf{g}}$ of the temperature gradient serves as one of them, and $\mathcal{F}_{ij}=\{\hat{\mathbf{g}},\hat{\mathbf{u}}_{ij},\hat{\mathbf{n}}_{ij}\}$. The strain $\bar{\mathbf{E}}$ is a symmetric tensor and does not provide a single direction. For the elastic energy, we therefore take the reference directions from the boundary geometry, $\mathcal{F}_{ij}=\{\hat{\mathbf{u}}_{ij},\hat{\mathbf{n}}_{ij},\hat{\mathbf{u}}_{ij}\times\hat{\mathbf{n}}_{ij}\}$, and include the contractions of $\bar{\mathbf{E}}$ with them.  We do not use the principal axes of $\bar{\mathbf{E}}$ as reference directions in three dimensions because they have no continuous ordering and become undefined when two eigenvalues coincide, as for uniaxial strain. The orientation of a grain relative to the loading is instead described by the node features $\mathbf{c}_i\cdot\bar{\mathbf{E}}\mathbf{c}_i$ and $\mathbf{c}_i\cdot\bar{\mathbf{E}}^2\mathbf{c}_i$. Together with the strain invariants $\operatorname{tr}\bar{\mathbf{E}}^m$, $m=1,2,3$, they determine the squared components of $\mathbf{c}_i$ along the principal axes. The invariant features are then
\begin{equation}\label{eq:invfeat}
\begin{gathered}
\mathbf{v}\cdot\mathbf{w},\qquad \det[\mathbf{v}_1,\mathbf{v}_2,\mathbf{v}_3],\qquad \mathbf{v}\cdot\mathbf{M}_k\,\mathbf{w}, \qquad\mathbf{v}\cdot\bar{\mathbf{E}}\,\mathbf{w},\qquad \operatorname{tr}\bar{\mathbf{E}}^m,
\end{gathered}
\end{equation}
with $\mathbf{v},\mathbf{w}\in\mathcal{F}_{ij}$, $k\in\{i,j\}$ and $m\le3$, where the two strain terms are used for the elastic energy only. The misorientation of a grain pair enters as $(\mathbf{c}_i\cdot\mathbf{c}_j)^2=\operatorname{tr}(\mathbf{M}_i\mathbf{M}_j)$.

Apart from the global orientation of the sample, the invariant features retain all information contained in the lab-frame inputs. If the three directions in $\mathcal{F}_{ij}$ are linearly independent, they form a basis, generally a non-orthogonal one, whose geometry is given by the scalar products $\mathbf{v}\cdot\mathbf{w}$. The six contractions $\mathbf{v}\cdot\mathbf{M}_k\mathbf{w}$ are the components of $\mathbf{M}_k$ in this basis and determine it uniquely, and the same applies to $\bar{\mathbf{E}}$. The invariant frame thus amounts to expressing all tensors in a basis attached to the grain boundary, which corresponds to a canonicalization of the orientation~\cite{Kaba2022}. This basis degenerates when the three directions are coplanar, for example when $\hat{\mathbf{u}}_{ij}$ and $\hat{\mathbf{n}}_{ij}$ are parallel.

In two dimensions the construction simplifies. The directional features of the thermal targets reduce to
\begin{equation}
\hat{\mathbf{u}}_{ij}\cdot\hat{\mathbf{g}},\qquad \hat{\mathbf{n}}_{ij}\cdot\hat{\mathbf{g}},\qquad \det[\hat{\mathbf{u}}_{ij},\hat{\mathbf{g}}].
\end{equation}
For the elastic energy, the principal axis of $\bar{\mathbf{E}}$ is described by a single angle $\phi_E$ in two dimensions and replaces $\hat{\mathbf{g}}$ as the reference direction. Since $\phi_E$ is defined only modulo $180^\circ$, all angles relative to it appear in doubled form, e.g.\ $\cos2(\psi_u-\phi_E)$ for the centroid direction, and the misorientation enters as $\cos4(\phi_j-\phi_i)$ and $\sin4(\phi_j-\phi_i)$. Tables~\ref{tab:feat2d} and~\ref{tab:feat3d} in Appendix~\ref{app:features} list the complete feature sets of every model.

Under a reflection, the features that contain a determinant, a cross product or the sine of an angle difference (in 2D) change sign. The map $\mathcal{I}$ is therefore exactly invariant under rotations and equivariant up to these signs under reflections. The exactly equivariant models of Section~\ref{sec:models} address this remaining symmetry.

\subsection{Surrogate models and training}
\label{sec:models}
Let $x$ denote one sample of the grain graph, with the features of Section~\ref{sec:features}, and let $g\circ x$ be the same sample with all directions, orientations and loadings transformed by $g\in O(d)$. Here, $O(d)$ is the orthogonal group of rotations and reflections in $d\in\{2,3\}$ dimensions. The targets are scalars that do not depend on the placement of the sample in the laboratory, so a surrogate $\hat{y}_\theta$ with weights $\theta$ should satisfy
\begin{equation}\label{eq:invariance}
\hat{y}_\theta(g\circ x)=\hat{y}_\theta(x)\qquad\forall\, g\in O(d).
\end{equation}
The four strategies compared in this work enforce~\eqref{eq:invariance} at different places: nowhere, in the loss, in the input features, or in the architecture. We define them here and give the details of the networks and the training in Sections~\ref{sec:models-mpnn}--\ref{sec:models-training}. With $f_\theta$ the message-passing network of Section~\ref{sec:models-mpnn}, $\mathbf{x}$ the feature vectors in the lab frame, $\mathcal{I}$ the invariant-frame map of Section~\ref{sec:features-frames} and $\mathcal{L}$ the training loss of Section~\ref{sec:models-training}, the four surrogates are
\begin{subequations}\label{eq:strategies}
\begin{align}
&\text{lab frame:}\notag\\
&\quad \hat{y}_\theta=f_\theta(\mathbf{x}),\label{eq:strat-lab}\\
&\text{augmentation:}\notag\\
&\quad \hat{y}_\theta=f_\theta(\mathbf{x}),\quad
  \min_\theta\,\mathbb{E}_{g}\,\mathcal{L}\bigl(f_\theta(g\circ\mathbf{x}),y\bigr),\label{eq:strat-aug}\\
&\text{invariant frame:}\notag\\
&\quad \hat{y}_\theta=f_\theta\bigl(\mathcal{I}(\mathbf{x})\bigr),\quad
  \mathcal{I}(g\circ\mathbf{x})=\mathbf{P}_g\,\mathcal{I}(\mathbf{x}),\label{eq:strat-inv}\\
&\text{exactly equivariant:}\notag\\
&\quad \hat{y}_\theta=f^{\mathrm{eq}}_\theta(\tilde{\mathbf{x}}),\quad
  \mathbf{h}^{(l)}(g\circ x)=\rho_l(g)\,\mathbf{h}^{(l)}(x).\label{eq:strat-eq}
\end{align}
\end{subequations}
The first three share one network and differ only in its inputs and training objective. In the lab frame~\eqref{eq:strat-lab} nothing enforces~\eqref{eq:invariance}, and the network has to learn it from the orientations present in the training data. Augmentation~\eqref{eq:strat-aug} trains on randomly rotated and reflected copies of each sample. Here, $\mathbb{E}_g$ is the expectation over random $g\in O(d)$, which we approximate by drawing a new $g$ for each sample in every epoch. The training distribution then contains every orientation with equal probability, so the expected loss is minimized by an invariant network. Augmentation does not, however, constrain the actual trained network to be invariant. In the invariant frame~\eqref{eq:strat-inv}, the second relation is a property of the map $\mathcal{I}$, not a training constraint. $\mathbf{P}_g$ is the identity for rotations, so the prediction is unchanged for every $\theta$. For reflections, $\mathbf{P}_g$ flips the sign of the features that contain a determinant or cross product. The network is free to respond to this sign flip. Nothing in the model makes the predictions invariant under reflections, so the network can only learn this invariance from the training data. The lab-frame model must learn this invariance for rotations in the same way. The exactly equivariant models~\eqref{eq:strat-eq} (Section~\ref{sec:models-equivariant}) transform every hidden state $\mathbf{h}^{(l)}$ of layer $l$ by a known representation $\rho_l$ of $O(d)$. They read the prediction out from the invariant channels only, so that~\eqref{eq:invariance} holds for all $g$ and every $\theta$. In two dimensions, the input is $\tilde{\mathbf{x}}=\mathcal{I}(\mathbf{x})$ and $\rho_0(g)=\mathbf{P}_g$. The parity-graded network keeps the invariant frame and propagates its signs through a modified message-passing network. In three dimensions the input is $\tilde{\mathbf{x}}=\mathbf{x}$, $\rho_0(g)$ is the action of $g$ on the lab-frame vectors and tensors, and the network is replaced by an equivariant one built with e3nn~\cite{Geiger2022}. Table~\ref{tab:strategies} summarizes the four strategies.

\begin{table}[tbp]
\centering
\caption{Where invariance~\eqref{eq:invariance} under rotations and reflections is enforced in the experiments.}
\label{tab:strategies}
\footnotesize
\setlength{\tabcolsep}{4pt}
\begin{tabular}{@{}llll@{}}
\toprule
Strategy & Enters in & Rot. & Refl. \\
\midrule
Lab frame & nowhere & learned & learned \\
Augmentation & loss & learned & learned \\
Invariant frame & features & exact & learned \\
Parity-graded (2D) & features, layers & exact & exact \\
e3nn (3D) & layers & exact & exact \\
\bottomrule
\end{tabular}
\end{table}

\subsubsection{Message-passing network}
\label{sec:models-mpnn}

The network~\cite{Gilmer2017} maps node, edge and global features to hidden states $\mathbf{h}_i$ of grain $i$ and $\mathbf{e}_{ij}$ of the boundary between grains $i$ and $j$, both of width $H=128$. It updates the node states over $L=5$ layers,
\begin{equation}\label{eq:mpnn}
\begin{gathered}
\mathbf{m}_{ij} = \phi_m\!\left(\mathbf{h}_i,\mathbf{h}_j,\mathbf{e}_{ij}\right),\\
\mathbf{h}_i \leftarrow \mathrm{LN}\!\left(\mathbf{h}_i + \phi_u\!\left(\mathbf{h}_i,\ \tfrac{1}{|\mathcal{N}_i|}\textstyle\sum_{j\in\mathcal{N}_i}\mathbf{m}_{ij}\right)\right),
\end{gathered}
\end{equation}
where $\mathbf{m}_{ij}$ is the message from grain $j$ to grain $i$, $\mathcal{N}_i$ are the neighbors of grain $i$, $\phi_m$ and $\phi_u$ are two-layer perceptrons and $\mathrm{LN}$ denotes layer normalization. Per-grain targets are read out from the final node state, per-boundary targets from both grain states and the edge state, averaged over the two directions of the boundary. The network has the same architecture for all targets, datasets and input representations, with about 630,000 to 660,000 parameters depending on the number of input features.

As a second reference between the mean-field estimate and the networks, we fit ordinary least-squares models on the same features. These linear floors measure how much of each target is explained without message passing.

\subsubsection{Exactly equivariant models}
\label{sec:models-equivariant}

This section gives the details of the exactly equivariant models of Eq.~\eqref{eq:strat-eq}. Every hidden state transforms by a known representation $\rho_l$ of $O(d)$, so that rotations and reflections are exact for any value of the weights. In two dimensions $\rho_l$ is a sign and the message-passing network of Section~\ref{sec:models-mpnn} is modified to track it on the invariant-frame features. In three dimensions $\rho_l$ is a sum of irreducible representations of $O(3)$ and the network is replaced by an equivariant one that operates directly on the lab-frame vectors and tensors. We describe the two models in turn.

\paragraph{Parity-graded network in two dimensions:} Under a reflection, every invariant-frame feature either stays the same or changes its sign. We call features that keep their sign even, and features that change sign odd. The odd features are those built from a determinant or the sine of an angle difference, such as $\det[\hat{\mathbf{u}}_{ij},\hat{\mathbf{g}}]$, and are marked $\ddagger$ in Table~\ref{tab:feat2d}. The product of two odd quantities is even, and the product of an even and an odd quantity is odd. The parity-graded network keeps track of this behavior in its hidden states. Each hidden state is split into a set of even channels and a set of odd channels, and every layer is restricted to operations that respect these two product rules. Even channels may enter the update of both sets, whereas odd channels contribute to the even channels only through products of two odd channels. The even channels are normalized by layer normalization as before. The odd channels are only rescaled by their root mean square, because subtracting a mean would not preserve their change of sign. The targets are read out from the even channels alone, so that a sample and its mirror image receive identical predictions by construction. The parity-graded models have about 550,000 parameters.

\paragraph{Equivariant network in three dimensions:} Here we replace the message-passing network by an equivariant network that follows the NequIP architecture~\cite{Batzner2022} and is built with e3nn~\cite{Geiger2022}. The principle is the same as for the parity grading, with a finer classification of the hidden channels. Instead of two classes, every channel belongs to an irreducible representation of $O(3)$, i.e.\ it is a scalar, a vector or a higher-order tensor with a known behavior under rotations and reflections. The layers combine channels only through tensor products, which map quantities of these types to quantities of these types. The tensor product of two vectors, for example, yields their scalar product, their cross product, and a traceless symmetric tensor. Since every operation is equivariant, the network as a whole is equivariant for any value of its weights, and its scalar outputs are invariant.

The equivariant network receives the directional inputs of the lab frame together with their transformation behavior. The $c$-axis of each grain is encoded as spherical harmonics $Y_2(\mathbf{c}_i)\oplus Y_4(\mathbf{c}_i)$, the loading $\bar{\mathbf{g}}$ or $\operatorname{dev}\bar{\mathbf{E}}$ as a vector or a traceless tensor, and the boundary directions $\hat{\mathbf{u}}_{ij}$ and $\hat{\mathbf{n}}_{ij}$ as spherical harmonics on the edges. Only even degrees are used for the $c$-axis, because $\mathbf{c}_i$ and $-\mathbf{c}_i$ describe the same grain (the same reason as for $\mathbf{M}_i$ in Section~\ref{sec:features-frames}). Neither reference directions nor hand-built invariants are required, because the network can form invariants such as $\mathbf{c}_i\cdot\bar{\mathbf{E}}\mathbf{c}_i$ or $\hat{\mathbf{g}}\cdot\mathbf{M}_i\hat{\mathbf{g}}$ itself in every layer. These include higher-order products that the invariant frame does not contain. The model has about 800,000 parameters.

\subsubsection{Training}
\label{sec:models-training}

Each network learns the residual $\delta$ of its target with respect to the mean-field estimate of Section~\ref{sec:methods-meanfield}. For the thermal targets $y\in\{\Phi_i,\Pi_{ij}\}$, it is the difference to the fitted estimate $y^{\mathrm{mf}}$ of~\eqref{eq:mf-log} in logarithmic space. For the elastic energy, it is the difference to~\eqref{eq:mf-energy} per unit grain volume,
\begin{equation}\label{eq:residual}
\begin{gathered}
\delta = \log y - \log y^{\mathrm{mf}}\quad\text{(thermal)},\\
\delta_i = \frac{\Psi_i-\Psi_i^{\mathrm{mf}}}{|\Omega_i|}\quad\text{(elastic)}.
\end{gathered}
\end{equation}
The network thus predicts a correction to the energy density $\Psi_i/|\Omega_i|$ rather than to the extensive energy $\Psi_i$, which is dominated by the volume factor that the mean-field estimate~\eqref{eq:mf-energy} already carries. The residual is scaled by its standard deviation $\sigma$. The network output $\hat{z}$ is trained to match the scaled residual $z$ by minimizing the mean squared error over the $N$ grains or boundaries of a batch,
\begin{equation}\label{eq:loss}
z = \frac{\delta}{\sigma},\qquad
\mathcal{L} = \frac{1}{N}\sum_{n=1}^{N}\left(\hat{z}_n-z_n\right)^2.
\end{equation}
The prediction of a target is recovered by inverting these steps,
\begin{equation}\label{eq:prediction}
\begin{gathered}
\hat{y} = y^{\mathrm{mf}}\exp\left(\sigma\hat{z}\right)\quad\text{(thermal)},\\
\hat{\Psi}_i = \Psi_i^{\mathrm{mf}} + |\Omega_i|\,\sigma\hat{z}_i\quad\text{(elastic)},
\end{gathered}
\end{equation}
so that a network with zero output returns the mean-field estimate.

Optimization uses AdamW~\cite{Loshchilov2018} with learning-rate reduction on plateau and early stopping on the validation loss. The full settings are listed in Appendix~\ref{app:models}. The data are split by sample, with $20\%$ as the held-out test set and $10\%$ of the remainder as the validation set. The mean-field baselines, the feature standardization and $\sigma$ are fitted on the training and validation data only, so no quantity in this work is fitted on the test set. Every model is trained once, with the same seed. To study data efficiency, each model is additionally trained on nested subsets of $5$, $15$ and $50\%$ of the training samples, drawn once and shared by all strategies. The augmented objective~\eqref{eq:strat-aug} is realized by data augmentation of the lab-frame inputs in the training data only (details in Appendix~\ref{app:models}).

\subsection{Evaluation metrics}
\label{sec:metrics}

All metrics are evaluated on the held-out test samples. We measure how well a model resolves a target within a microstructure, how much its predictions change under a symmetry transformation, how expensive it is at inference and how well the effective constitutive tensors are recovered.

\subsubsection{Accuracy metrics}
\label{sec:metrics-accuracy}

The pooled coefficient of determination over all test grains is dominated by the variation of the loading between samples, which the mean-field estimate already captures (it alone reaches a pooled value of 0.91 to 0.995 on the per-grain targets, Tables~S1 and~S2). We therefore report the coefficient of determination within samples,
\begin{equation}\label{eq:within-r2}
R^2_{\mathrm{within}} = 1 - \frac{\sum_i (\tilde{y}_i - \tilde{\hat{y}}_i)^2}{\sum_i \tilde{y}_i^2},\qquad
\tilde{y}_i = y_i - \langle y\rangle_{R(i)},
\end{equation}
where $\langle\cdot\rangle_{R(i)}$ is the mean over the sample containing grain or boundary $i$. $R^2_{\mathrm{within}}$ thus measures only the part of the target that has to be learned from the graph. The thermal targets are evaluated in logarithmic space, in which they are trained, and the elastic energy as the energy density $\Psi_i/|\Omega_i|$. As an interpretable error for the thermal targets we report $\exp(\mathrm{RMSE})$, the factor by which a single prediction typically deviates from the reference; for small errors, $\exp(\mathrm{RMSE})-1$ is the relative root-mean-square error. For the elastic energy we report the median over samples of the relative error $\sum_i|\Psi_i-\hat{\Psi}_i| \,/\, \sum_i|\Psi_i|$.

\subsubsection{Equivariance test}
\label{sec:equivariance-audit}

To quantify how far a trained model is from invariance~\eqref{eq:invariance}, we transform the inputs of a subset of the test samples by rotations and reflections and measure the change of the predictions relative to the model's own test error,

\begin{equation}\label{eq:audit}
\varepsilon_g = \frac{\big\langle\,\big(\hat{y}(g\circ x) - \hat{y}(x)\big)^2\,\big\rangle}{\mathrm{MSE}_{\mathrm{test}}},
\end{equation}
where $g\circ x$ denotes the sample $x$ with all positions, directions, orientations and loadings transformed by $g$, and $\langle\cdot\rangle$ averages over grains or boundaries, samples and sampled transformations. We report the equivariance errors $\varepsilon_{\mathrm{rot}}$ over random rotations and $\varepsilon_{\mathrm{mir}}$ for a reflection. A value of zero means the model is exactly invariant; a value of order one means that a transformation moves the predictions by as much as the model's own error. The transformations are sampled differently in two and three dimensions (Appendix~\ref{app:models}).

\subsubsection{Inference cost}
\label{sec:metrics-cost}

To compare inference cost, we time how long the finite-element solver and the surrogates take to compute the thermal and mechanical targets for one sample of $N$ grains. The reported finite-element time consists of the assembly and linear solve of both problems at the mesh resolution of the datasets. We report the median of five samples per grain count, from 10 to 750 grains. A higher $N$ was not feasible due to computational constraints of the solver. For the surrogates, we add up the forward passes of the three networks ($\Phi_i$, $\Pi_{ij}$ and $\Psi_i$) of one strategy. We run them on random nearest-neighbor graphs with the same mean number of neighbors as the datasets, from 10 to $10^{4}$ grains. We report the median of 20 calls after one warm-up. Both are timed on one core of an Intel Xeon Gold 6336Y at $2.4$\,GHz. Since neural networks usually run on GPUs, we repeat the surrogate timing on an NVIDIA RTX A5000, with every call synchronized.

\subsubsection{Extraction of effective constitutive tensors}
\label{sec:tensor_extraction}

Equations \eqref{eq:ceff}--\eqref{eq:keff} identify effective constitutive tensors like $\mathbb{C}^\text{eff}$ and $\mathbb{K}^\text{eff}$ as coefficients of the quadratic forms describing elastic energy and thermal dissipation for a homogeneous material. In practice, we determine the  tensor components by expanding the corresponding quadratic form (see Equation  \eqref{eq:homo_mech}) in monomials of the applied loading components and estimating the resulting coefficients by ordinary least squares (OLS). Thus, for a given sample at an applied macroscopic strain $\bar{\mathbf{E}}_r$ and prescribed $\Delta\theta$, the total elastic energy can be approximated as:
\begin{equation}\label{eq:mech_regression}
  \begin{aligned}
  \mathcal{J}_{\mathrm{mech},r} \approx {}&
  c_0
  +\vol(\Omega)\Delta\theta
  \sum_{i=1}^{n_\mathrm{v}}M_i^{\mathrm{eff}} e_{r,i}
  \\
  &+\frac{\vol(\Omega)}{2}
  \sum_{i=1}^{n_\mathrm{v}}C_{ii}^{\mathrm{eff}} e_{r,i}^{2}
  +\vol(\Omega)
  \sum_{i<j} C_{ij}^{\mathrm{eff}} e_{r,i}e_{r,j},
  \end{aligned}
  \end{equation}
where $e_{r,i}$ are engineering strain components of the applied load, $c_0$ is a fitted strain-independent intercept, and $n_\mathrm{v}=3$ in 2D or $n_\mathrm{v}=6$ in 3D is the number of independent strain components. Stiffness tensor and strain components are expressed in Voigt notation, which we use here only to enumerate the independent components for the fit. The ${\mathcal{J}_{\mathrm{mech},r}}$ values are obtained either through FEM calculations or from neural surrogate models. The total number of regression coefficients is 10 (including 6 independent stiffness components) in 2D and 28 (21 independent stiffness components) in 3D.

To obtain an OLS solution, a set $\bigl\{(\bar{\mathbf{E}}_r,\mathcal{J}_{\mathrm{mech},r})\bigr\}_{r=1}^{n}
$ is needed for each sample at a prescribed $\Delta\theta$. Under the assumed temperature-independent linear thermoelastic model, total elastic energy is quadratic in strain and its stiffness coefficients are independent of $\Delta\theta$. However, neural surrogates are not constrained to preserve this behavior and can exhibit both $\Delta\theta$-sensitive stiffness tensors and deviations from quadraticity. While we have observed only minor deviations, we nonetheless use the same strain amplitude and $\Delta\theta$ for FEM and surrogates. Each nonzero applied strain tensor has a Frobenius norm of $\sqrt{2}\times 10^{-4}$, and a fixed $\Delta\theta$ is prescribed across all samples. The FEM stiffness estimates hardly change with the choice of strain probes, so a small set of loading states is enough, which keeps the number of FEM solves low. In contrast, stiffness estimates for neural surrogates are more sensitive to the choice of strain probes. We found that an overdetermined loading set of 25 (for 2D) and 85 (for 3D) mixed strain states produced the highest quality quadratic fits relative to held-out strain states. 

A similar protocol is adopted for extracting effective thermal conductivity coefficients. For a given sample and an applied macroscopic temperature gradient $\bar{\mathbf{g}}_r$, the total thermal dissipation can be approximated as:
\begin{equation}\label{eq:heat_regression}
  \mathcal{J}_{\mathrm{heat},r}
  \approx
  \frac{\vol(\Omega)}{2}
  \sum_{i=1}^{d} K_{ii}^{\mathrm{eff}} g_{r,i}^{2}
  +\vol(\Omega)
  \sum_{i<j} K_{ij}^{\mathrm{eff}} g_{r,i}g_{r,j},
  \end{equation}
where $g_{r,i}$ are the components of the applied thermal gradient and $d$ refers to the dimension. Symmetry leaves only three independent conductivity components to fit in 2D and six in 3D. Following the same arguments as the mechanical case, we estimate neural surrogate tensor components using overdetermined sets of 12 and 48 temperature-gradient states, respectively, each with magnitude 1 K/m.  The FEM reference tensors use a more compact set of 6 and 12 fitting states. 

\subsubsection{Effective tensor accuracy}
\label{sec:metrics-homog}
We restrict our evaluation to predicting the tensors $\mathbb{C}^\text{eff}$ and $\mathbb{K}^\text{eff}$ across the test set (we do not consider $\mathbb{M}^\text{eff}$). As described in Section~\ref{sec:tensor_extraction}, the tensors are extracted for each test sample according to the corresponding FEM and neural surrogate OLS protocol. Overall accuracy was measured by the relative Frobenius error: 
\begin{equation}\label{eq:relative_frobenius_error}
    \varepsilon_s
    = 100\% \times\,
    \frac{
      \lVert \widehat{\mathbf{T}}_s - \mathbf{T}^{\mathrm{FEM}}_s \rVert_{\mathrm{F}}
    }{
      \lVert \mathbf{T}^{\mathrm{FEM}}_s \rVert_{\mathrm{F}}
    },
  \end{equation}
where $s$ indexes the test samples, $\widehat{\mathbf{T}}_s$ and $\mathbf{T}^{\mathrm{FEM}}_s$ denote the surrogate prediction and corresponding FEM reference, respectively, for stiffness or conductivity.  The notation $\lVert \cdot \rVert_{\mathrm{F}}$ denotes the Frobenius norm of the full matrix, including both mirrored off-diagonal entries. The resulting percentage errors are computed per sample and then averaged over the test set.

\section{Results and discussion}
\label{sec:results}

All strategies reach high absolute accuracy. Pooled over all test grains, every network reproduces the finite-element reference with a coefficient of determination of at least $0.999$ for the per-grain targets and above $0.92$ for the per-boundary target. Because of the limitations of pooled values described in Section~\ref{sec:metrics-accuracy}, all comparisons in this section are in terms of $R^2_{\mathrm{within}}$. Sections~\ref{sec:results-cubic} and~\ref{sec:results-hex} compare the strategies on the two datasets, and Sections~\ref{sec:results-data}, \ref{sec:eff_tensor_results} and~\ref{sec:results-cost} cover their data efficiency, the effective tensors and their inference cost. Section~\ref{sec:discussion} discusses the findings. The quantitative results are shown in Figs.~\ref{fig:ladder}--\ref{fig:cost}, and tabulated in the supplementary material.

\begin{figure*}[!tbp]
\centering
\includegraphics[width=\textwidth]{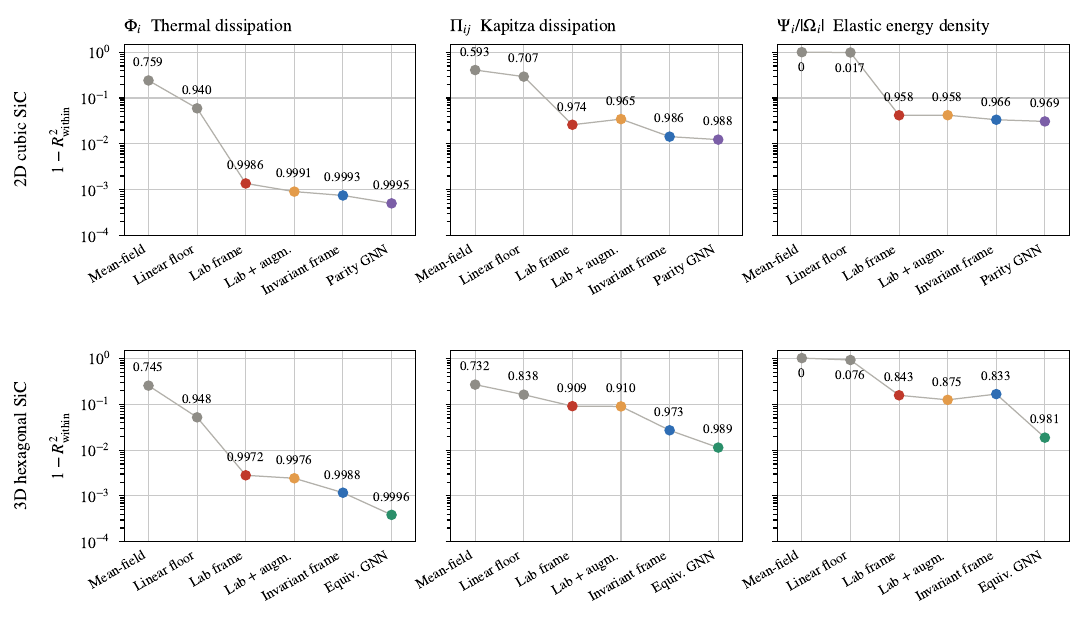}
\caption{Held-out $R^2_{\mathrm{within}}$ of every stage, shown as the unexplained fraction $1-R^2_{\mathrm{within}}$ on a logarithmic axis so that differences close to one remain visible; $R^2_{\mathrm{within}}$ values are printed at the points. Columns: the three targets, with the elastic energy evaluated as a density; rows: the two datasets. The linear floor is the best linear model on the full feature set of Section~\ref{sec:features}. The four strategies differ only in their inputs, except for the exactly equivariant model of each dataset, the parity GNN in two dimensions and the equivariant GNN in three.}
\label{fig:ladder}

\end{figure*}

\begin{figure*}[!tbp]
\centering
\includegraphics[width=\textwidth]{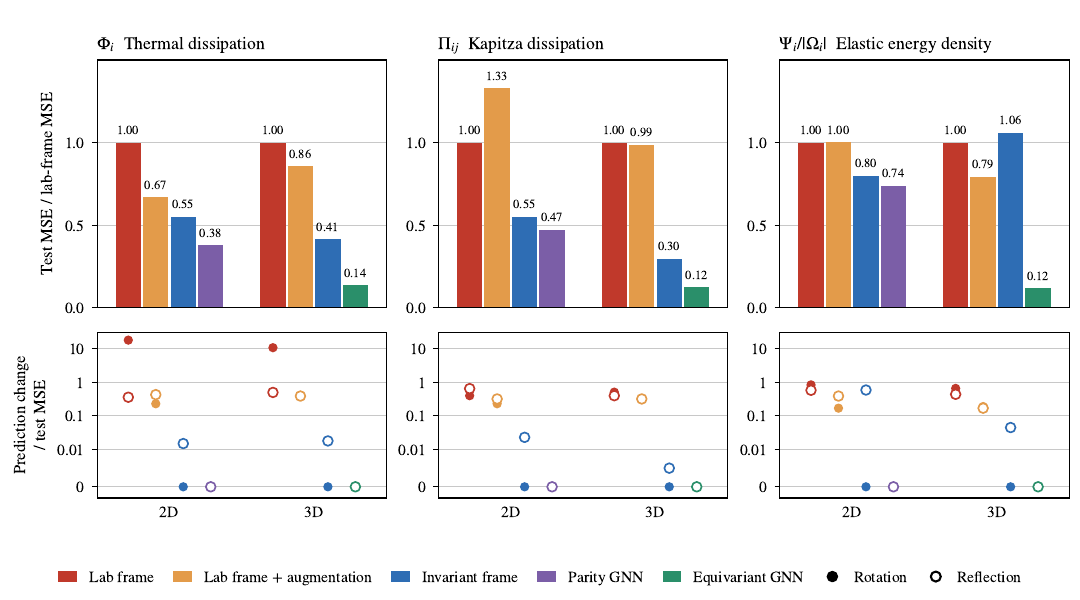}
\caption{Top: held-out mean squared error of every model relative to the lab-frame model of the same target and dataset. Bottom: the equivariance test of Section~\ref{sec:equivariance-audit}, the change of the predictions under a rotation (filled) and a reflection (open) of the test samples, divided by the model's own test error; the exact models sit at zero. The test protocols of the two datasets differ, so values are comparable within one dataset only.}
\label{fig:arms}
\end{figure*}

\subsection{Two-dimensional cubic case}
\label{sec:results-cubic}

Figure~\ref{fig:ladder} shows the accuracy of the mean-field estimates and the linear floors, followed by the four symmetry encoding strategies. For the energy density, the mean-field estimate assigns by construction one density to all grains of a sample. Its contribution to the energy is the trivial volume and loading scaling, visible only in the pooled metrics (Table~S1 of the supplementary material). The same applies to the linear floor, which is not noticeably better.

All four networks reach comparable absolute accuracy, removing more than $90\,\%$ of the remaining mean-field error. The grain dissipation is predicted to within a typical factor of $1.03$ and the energy with a median relative error of $1.2\,\%$ per sample. The Kapitza dissipation, which spans several orders of magnitude per sample, is predicted to within a typical factor of $1.27$ per boundary. Summed per sample, the median relative error is $3.5\,\%$. Most of the per-boundary error sits at boundaries nearly parallel to the temperature gradient, where the normal flux vanishes and the logarithm amplifies a small absolute error. Figure~S2a of the supplementary material shows this for one sample, where the errors in predicting the interfacial dissipation are concentrated at boundaries aligned with the applied gradient. Figure~S2b shows that the error rises in the same way with the alignment of the boundary in both datasets.

The equivariance test (Fig.~\ref{fig:arms}, bottom) shows that the lab-frame models do not learn the symmetry from data. After 35,000 training samples, their predictions still change under a rotation of the sample by up to $\varepsilon_{\mathrm{rot}} = 18$ for the grain dissipation. Augmentation reduces this value by two orders of magnitude for the grain dissipation and about half for the other targets, but not to zero. Its effect on the accuracy differs from target to target.

The parity GNN is the most accurate model on every target, despite having fewer parameters than the message-passing network. This advantage cannot be explained by the reflection symmetry it adds, since the invariant frame is already nearly reflection invariant on thermal targets. The parity-graded architecture contains a better inductive bias in its own right.

\subsection{Three-dimensional hexagonal case}
\label{sec:results-hex}

The baselines behave as in the two-dimensional case. The mean-field estimates explain about three quarters of the variation of the thermal targets within a sample and none of that of the energy density (Fig.~\ref{fig:ladder}).

On both dissipation targets, the ranking of the strategies is the same as in two dimensions, with larger differences between them (Fig.~\ref{fig:arms}). The equivariant GNN is the most accurate model, followed by the invariant frame, and both are clearly ahead of the two lab-frame models.

As in two dimensions, the lab-frame models are not invariant ($\varepsilon_{\mathrm{rot}}=11$ for the grain dissipation). Augmentation reduces this by more than an order of magnitude but not to zero. The invariant frame is exactly rotation-invariant and nearly reflection-invariant, while the equivariant GNN is exact under both.

For the elastic energy density, the equivariant GNN is again the most accurate model by a wide margin. The three input representations of the message-passing network lie well below it and in a different order than for the dissipation targets, with the augmented model first and the invariant frame last (Fig.~\ref{fig:ladder}). This order does not change when the network is enlarged (Table~S2 of the supplementary material). The order does change with the amount of training data. With $5\,\%$ and $15\,\%$ of the training samples, the invariant frame reaches an $R^2_{\mathrm{within}}$ of $0.65$ and $0.70$, while both lab-frame models stay below $0.13$ (Section~\ref{sec:results-data}). For this target, the invariant frame is therefore the better input representation when data are scarce, but it gains less from additional data than the lab-frame models, and neither approaches the equivariant network. A possible explanation is given in Section~\ref{sec:discussion}.

Figure~S3 of the supplementary material shows one test sample with the finite-element reference, the prediction of the equivariant GNN and their difference.

\subsection{Data efficiency}
\label{sec:results-data}

\begin{figure*}[!tbp]
\centering
\includegraphics[width=\textwidth]{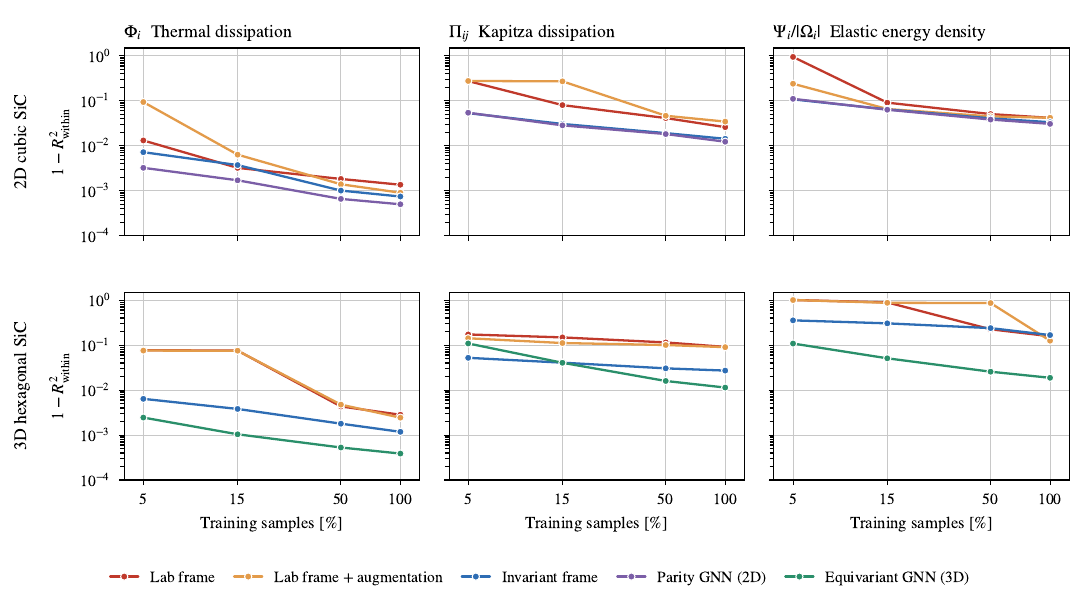}
\caption{Data efficiency. Held-out $R^2_{\mathrm{within}}$ against the fraction of training samples, for all strategies, in two and three dimensions; the subsets are nested and identical across strategies. Axes as in Fig.~\ref{fig:ladder}. Full data in Table~S3 of the supplementary material.}
\label{fig:data}
\end{figure*}

Figure~\ref{fig:data} repeats the comparison on nested subsets of the training samples. Built-in symmetry has its largest advantage when data are scarce, because it is satisfied by construction, whereas the lab-frame models have to spend part of their data on learning it. Augmentation is not a substitute for this and is even worse than the plain lab frame in the low-data regime. Symmetry built into the model thus saves a factor of two to twenty in training data (approximated from the fraction of data needed to reproduce the lab-frame accuracy Figure~\ref{fig:data}). The factor shrinks as the lab frame learns the symmetry from data. The choice of strategy therefore matters most for mesoscale problems, in which data are expensive.

\subsection{Effective tensors}
\label{sec:eff_tensor_results}
\begin{figure*}[!tbp]
\centering
\includegraphics[width=\textwidth]{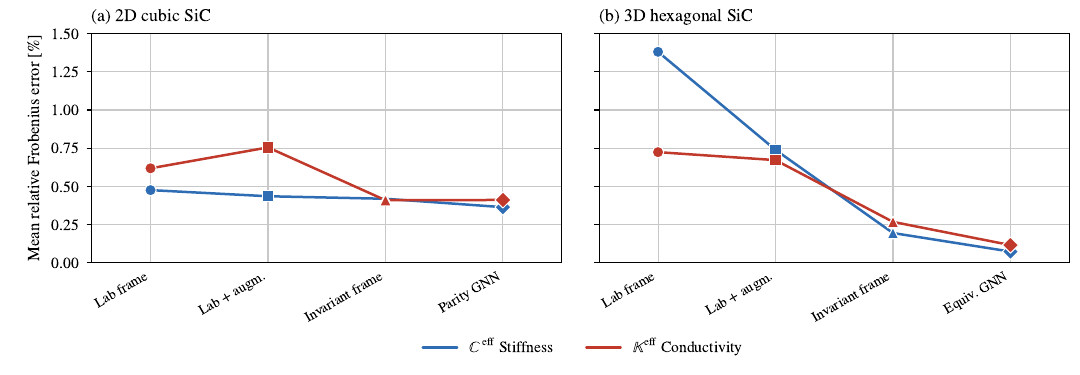}
\caption{Mean relative Frobenius errors of the surrogate-predicted effective stiffness and thermal-conductivity tensors for 2D c-SiC (left) and 3D h-SiC (right).}
\label{fig:tensor_results}

\end{figure*}

Although no tensor enters the training loss, all surrogates recover the effective tensors with mean relative Frobenius errors below 1.5\% (Fig.~\ref{fig:tensor_results}). The accuracy at the grain and boundary level therefore carries over to the effective response of the whole polycrystal. This transfer was not guaranteed. The tensor components come from differences between the summed predictions under different loadings, so the surrogates must get these differences right, not only each energy on its own. 

For the thermal conductivity, the tensor errors of the models largely follow their accuracy on the dissipation targets (Fig.~\ref{fig:arms}). The error generally decreases from the lab frame to the exactly equivariant models. The augmented model is the exception, with a spike in error that matches its worse accuracy in predicting Kapitza dissipation.

In contrast, the results for the stiffness tensor follow a pattern that is largely independent of that seen for predicting elastic energy density. Errors in the 2D stiffness tensors are nearly flat across different models, while for 3D there is consistent improvement in tensor prediction with increasing model complexity. The invariant model shows the largest discrepancy. Its elastic energy MSE is slightly worse than that of the lab-frame and augmented models, but its tensor predictions are noticeably better. 

Figure~S4 and Section~S2 of the supplementary material show how the tensor component subgroups contribute to the mean relative Frobenius error. The mean FEM tensors are dominated by their diagonal entries. Nevertheless, the weaker coupling components can contribute substantially to the mean relative tensor error. In part, this reflects the equal weighting of matrix entries in the Frobenius norm, since off-diagonal subgroups typically contribute more terms. More importantly, it reflects the accuracy of our models. Because the diagonal components carry the dominant response, low tensor errors require small diagonal errors. For sufficiently accurate models, the diagonal errors are comparable to those of the weaker coupling components, which remain less well resolved relative to their own magnitudes.

\subsection{Inference cost}
\label{sec:results-cost}

\begin{figure*}[tbp]
\centering
\includegraphics[width=\textwidth]{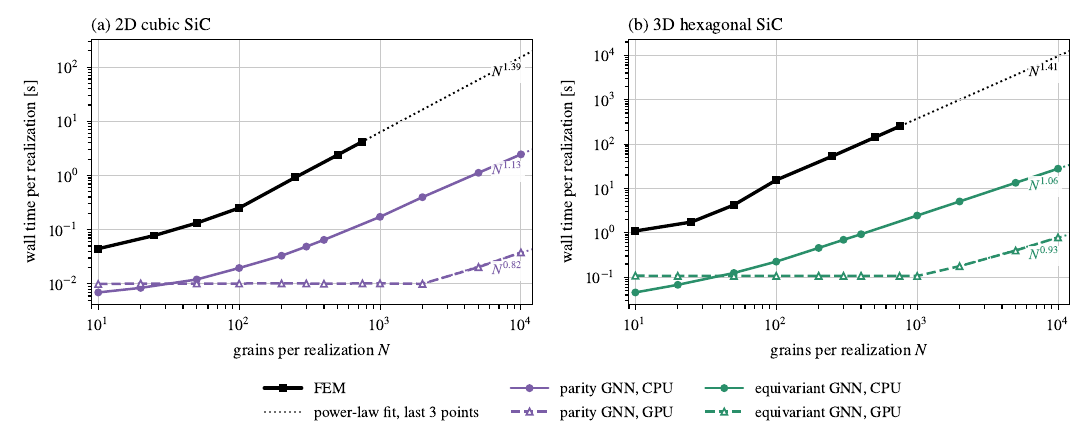}
\caption{Wall time to solve the total thermal and mechanical problem for one sample against the number of grains $N$, for (a) the two-dimensional and (b) the three-dimensional dataset.}
\label{fig:cost}
\end{figure*}

Figure~\ref{fig:cost} compares the time to solve the whole thermal and mechanical problem, for the finite-element solver and the surrogates. On one CPU thread the surrogates are one to three orders of magnitude faster. The gap widens with the number of grains, because the two approaches scale differently. The finite-element solve grows as $N^{1.4}$, while the surrogates grow approximately linearly. On a GPU, we find that the GNN model exhibits constant scaling up to about $1000$ grains due to overhead, but scales linearly once it is in a compute-bound regime.

\subsection{Discussion}
\label{sec:discussion}

The ranking of the strategies follows from how much of the symmetry each strategy leaves to be learned. A lab-frame network has to represent a function that is constant along every orbit of $O(d)$. Nothing in its architecture favors such functions, so its predictions still move under a rotation, even after 35,000 samples. Augmentation makes the invariant function the optimum of the loss, provided that a sample and its transformed copy are equally likely under the data distribution~\cite{Lawrence2026}, but leaves the network free to trade a symmetry violation for a better fit. Further, with a continuous group, a finite number of augmented copies never covers the orbit. The invariant frame and the exactly equivariant models remove the orbit from the problem, which is the source of the data-efficiency factor of Section~\ref{sec:results-data}. Reports that augmentation matches equivariance at scale~\cite{Brehmer2024} rest on orders of magnitude more data than mesoscale simulations can provide. In our regime, the advantage in accuracy shrinks with data, but the symmetry violation remains. More data makes a lab-frame model more accurate, not more symmetric. We expect the relative benefits of built-in symmetry to grow as the crystal-level physics becomes more expensive to simulate, since training data then cost more.

The parity GNN beats the invariant frame in two dimensions, although the frame is already nearly reflection-invariant on the thermal targets. The gain therefore comes from the grading itself. The grading forbids every product of an even and an odd channel in the output, and thereby removes functions that an energy or a dissipation cannot contain. The equivariant network in three dimensions carries the same idea further by building higher-order invariants in every layer, which is also why equivariant atomistic models outperform invariant ones~\cite{Batzner2022,Batatia2022}.

The three-dimensional elastic energy is the one target on which the invariant frame falls behind the lab frame with more data. A plausible mechanism is the following. The thermal frame contains the loading direction $\hat{\mathbf{g}}$, which is the same for every node and edge. The energy frame has no such shared direction, because a symmetric tensor does not define one, so each edge has its own frame. Within one hop, the missing shared direction does not matter. However, a node state aggregates its neighbors' orientations, each expressed in the basis of a different edge, and a later layer has to reconstruct them. The orientations of grains several hops away therefore have no direct path through the network. In the lab frame and in the equivariant network, all orientations share one basis, so this problem does not arise.

The effective tensors of Section~\ref{sec:eff_tensor_results} connect the findings of Sections~\ref{sec:results-cubic} to~\ref{sec:results-data} to the purpose of the surrogate. The networks never see a tensor during training and learn the contribution of one grain or one boundary under one loading. Recovering $\mathbb{C}^\text{eff}$ and $\mathbb{K}^\text{eff}$ to within $1.5\,\%$ nevertheless requires that the summed contributions respond correctly to differences between loadings, i.e.\ that the surrogate reproduces the second derivatives of the variational functionals and not only their values. That this works without a tensor term in the loss is direct evidence that the variational decomposition is the right training target. The result also shows that the physics that defines the effective properties is the same physics that partitions the functional into grain and boundary terms.

Cost and transferability follow from the same structural property. The decomposition of the variational functional makes the targets local. Locality makes the network independent of the number of grains, so a forward pass costs $\mathcal{O}(N)$ operations, while the resolved solve grows empirically as $N^{1.4}$ (Fig.~\ref{fig:cost}). The decomposition holds for any problem that derives from a potential, so the targets of a nonlinear or history-dependent response can be defined in the same way. What changes is that the mean-field estimate explains less and the network carries more, which makes the data efficiency of built-in symmetry even more important. Already in the linear setting, a speedup of at least one order of magnitude over the resolved solve brings tasks within reach that require many evaluations, such as statistics over large ensembles of microstructures and inverse problems such as microstructure design.

\section{Conclusion}
\label{sec:conclusion}
We explored various techniques for embedding crystal symmetries into a graph surrogate of a polycrystal for two datasets: two-dimensional cubic and three-dimensional hexagonal SiC. In both cases, we recommend that the symmetry be built in exactly. Invariant frames add little computational cost; we recommend their use when training data are scarce or inference cost must be minimal. Exactly equivariant networks are the most accurate models on every target and are the better choice when accuracy is worth a few-fold increase in inference cost. In our experiments, data augmentation did not consistently improve accuracy over the plain lab frame, and it left the predictions measurably non-invariant.

%\paragraph{Limitations}
We kept the setup deliberately simple, which leaves several directions open. The physics here is linear, the Kapitza conductance is the same on every boundary, and the targets are quadratic in the loading, so the mean-field estimate explains most of the variance and the network only corrects the residual. Nonlinear constitutive behavior and a Kapitza conductance that depends on the misorientation of real grain boundaries are natural next steps. All orientations in our datasets are uniformly random, so textured microstructures are another open case for every strategy. Every model was trained with a single seed. A single seed is enough for the large effects (the data-efficiency factors and the ordering of the strategies at small data), which lie far outside any plausible seed variation. It is not enough for small differences, such as the ordering of the two-dimensional energy models, so we draw no conclusion from them.

%\paragraph{Next steps}
This work is motivated by thermal protection systems for atmospheric entry~\cite{Fahrenholtz2014}. Predictive simulation of such a system couples the high-enthalpy flow to the response of the solid. A resolved finite-element polycrystal at every surface point is out of reach even at exascale, but the surrogates could serve as the material model on the solid side of such a coupled simulation. In these applications, the material is also exposed to extreme surface temperatures and heating rates, and its microstructure evolves during the flight through grain growth, oxidation at the grain boundaries and surface recession. Capturing this would require a surrogate on a graph that evolves with the microstructure.

The low cost of the surrogates also makes uncertainty quantification feasible. Since the stiffness and conductivity of one microstructure are obtained in less than a second, the scatter of properties such as the thermal-shock resistance~\cite{Hasselman1969} can be computed over large ensembles of microstructures and propagated to the component scale.

% Final paragraph needed - zoom way back out, and position the findings of our paper gain. Basically answer: so what?
For any surrogate of a microstructure, the question is whether and where the symmetry enters the model. Mesoscale-resolved data are expensive, thereby motivating data-efficient architectures. Even where data are plentiful, exact symmetry guarantees invariant predictions, which no amount of data provides. This guarantee becomes even more important when the surrogate is embedded in a simulation chain. Although we considered thermomechanics in one material, our methodology is general. The decomposition by variational structure, the mean-field estimate to correct, and frames taken from the physics of the loading carry over to other multiphysics problems in polycrystals that have a variational principle.

% Prints the CRediT authorship contribution statement from the \credit{} entries above.
\printcredits

\section*{Data availability}

The finite-element datasets used in this study (solver tables, meshes, preprocessed caches and the reference effective tensors of all specimens) are openly available on Zenodo at https://doi.org/10.5281/zenodo.25105090 under a CC BY 4.0 license \cite{rau2026}. The trained models of all strategies and training fractions are provided as release \texttt{models-v1} of the code repository.

\section*{Code availability}
The code used to generate the results in this paper is publicly available on GitHub at https://github.com/Nailujj/SiC-Thermoelasticity-Surrogate.

\section*{Declaration of generative AI use}
During the preparation of this work the authors used Claude Code (Anthropic) to assist with writing the software for data processing, model training and evaluation, to generate configuration files for the training runs, to support in writing the plotting scripts used to produce the figures, and to assist with editing the manuscript text and converting it to the journal template. All figures that show data are rendered directly from the simulation and evaluation results by these scripts. After using this tool, the authors reviewed, tested and edited the code, the text and all other output as needed and take full responsibility for the content of the published article.

\section*{Acknowledgements}

%chefsi
This material is based upon work supported by the Department of Energy, National Nuclear Security Administration under Award Number DE-NA0004266. This report was prepared as an account of work sponsored by an agency of the United States Government. Neither the United States Government nor any agency thereof, nor any of their employees, makes any warranty, express or implied, or assumes any legal liability or responsibility for the accuracy, completeness, or usefulness of any information, apparatus, product, or process disclosed, or represents that its use would not infringe privately owned rights. Reference herein to any specific commercial product, process, or service by trade name, trademark, manufacturer, or otherwise does not necessarily constitute or imply its endorsement, recommendation, or favoring by the United States Government or any agency thereof. The views and opinions of authors expressed herein do not necessarily state or reflect those of the United States Government or any agency thereof.

%AR
This material is based upon work supported by the National Science Foundation Graduate Research Fellowship Program under Grant No. 2141064. Any opinions, ﬁndings, and conclusions or recommendations expressed in this material are those of the authors and do not necessarily reﬂect the views of the National Science Foundation.

\appendix
\makeatletter
\@addtoreset{table}{section}
\@addtoreset{figure}{section}
\@addtoreset{equation}{section}
\makeatother
\renewcommand{\thetable}{\thesection.\arabic{table}}
\renewcommand{\thefigure}{\thesection.\arabic{figure}}
\renewcommand{\theequation}{\thesection.\arabic{equation}}

\section{Feature sets}\label{app:features}

Tables~\ref{tab:feat2d} and~\ref{tab:feat3d} list the input columns of every model of the two-dimensional cubic and the three-dimensional hexagonal case. $\langle|\Omega|\rangle$ is the mean grain size of the sample, $P_i$ the perimeter or surface area of grain $i$, $\ell_i$ its length in contact with the domain boundary, $N_g$ the number of grains, $L_{ij}$ the centroid distance and $\min(\sqrt{|\Omega_i|},\sqrt{|\Omega_j|})$ (2D) or $\min(\sqrt[3]{|\Omega_i|},\sqrt[3]{|\Omega_j|})$ (3D) the smaller grain size of a pair. Columns marked $\dagger$ change sign under $i\leftrightarrow j$; columns marked $\ddagger$ change sign under a reflection.

\begin{table*}[tbp]
\centering
\caption{Input columns of the two-dimensional cubic case. Rows marked ``both'' are shared by the lab-frame and the invariant-frame set; the thermal set is used for both $\Phi_i$ and $\Pi_{ij}$.}
\label{tab:feat2d}
\footnotesize
\begin{tabular}{@{}llp{0.66\textwidth}@{}}
\toprule
level & frame & columns \\
\midrule
\multicolumn{3}{@{}l}{\emph{Thermal targets}} \\
node & both & $\log|\Omega_i|$,\ $|\Omega_i|/\langle|\Omega|\rangle$,\ degree,\ $\log N_g$,\ $\log P_i$,\ $\ell_i/P_i$ \\
global & laboratory & $g_x$,\ $g_y$,\ $\log|\bar{\mathbf{g}}|^2$ \\
 & invariant & $\log|\bar{\mathbf{g}}|^2$ \\
edge & both & $\log L_{ij}$,\ $\log(\min\sqrt{|\Omega|}/L_{ij})$,\ $(\log|\Omega_j|-\log|\Omega_i|)^\dagger$,\ $\log|\Gamma_{ij}|$ \\
 & laboratory & $u_x^\dagger$,\ $u_y^\dagger$,\ $n_x^\dagger$,\ $n_y^\dagger$ \\
 & invariant & $(\hat{\mathbf{u}}\cdot\hat{\mathbf{g}})^\dagger$,\ $(\hat{\mathbf{u}}\times\hat{\mathbf{g}})^{\dagger\ddagger}$,\ $(\hat{\mathbf{n}}\cdot\hat{\mathbf{g}})^\dagger$ \\
\midrule
\multicolumn{3}{@{}l}{\emph{Elastic energy}} \\
node & both & $\log|\Omega_i|$,\ $|\Omega_i|/\langle|\Omega|\rangle$,\ degree,\ $\log P_i$,\ $\ell_i/P_i$ \\
 & laboratory & $\cos4\phi_i$,\ $(\sin4\phi_i)^\ddagger$ \\
 & invariant & $\cos4(\phi_i-\phi_E)$,\ $\sin4(\phi_i-\phi_E)^\ddagger$ \\
global & laboratory & $E_{xx}$,\ $E_{xy}^\ddagger$,\ $E_{yy}$,\ $\Delta\theta$,\ $\operatorname{tr}\bar{\mathbf{E}}$,\ $|\operatorname{dev}\bar{\mathbf{E}}|$ \\
 & invariant & $\operatorname{tr}\bar{\mathbf{E}}$,\ $|\operatorname{dev}\bar{\mathbf{E}}|$,\ $\Delta\theta$ \\
edge & both & $\log L_{ij}$,\ $(\log|\Omega_j|-\log|\Omega_i|)^\dagger$,\ $\log|\Gamma_{ij}|$,\ $\cos4(\phi_j-\phi_i)$,\ $\sin4(\phi_j-\phi_i)^{\dagger\ddagger}$ \\
 & laboratory & $u_x^\dagger$,\ $u_y^\dagger$,\ $n_x^\dagger$,\ $n_y^\dagger$ \\
 & invariant & $\cos2(\psi_u-\phi_E)$,\ $\sin2(\psi_u-\phi_E)^\ddagger$,\ $\cos2(\psi_n-\phi_E)$,\ $\sin2(\psi_n-\phi_E)^\ddagger$ \\
\bottomrule
\end{tabular}
\end{table*}

\begin{table*}[tbp]
\centering
\caption{Input columns of the three-dimensional hexagonal case. $\mathbf{M}_i=\mathbf{c}_i\otimes\mathbf{c}_i$; the projections $\mathbf{v}\cdot\mathbf{M}\mathbf{w}$ are taken for all six pairs $\mathbf{v},\mathbf{w}$ of the three frame vectors, as sums $\mathbf{M}_i+\mathbf{M}_j$ and differences $(\mathbf{M}_j-\mathbf{M}_i)^\dagger$, giving twelve columns.}
\label{tab:feat3d}
\footnotesize
\begin{tabular}{@{}llp{0.66\textwidth}@{}}
\toprule
level & frame & columns \\
\midrule
\multicolumn{3}{@{}l}{\emph{Thermal targets}} \\
node & both & $\log|\Omega_i|$,\ $|\Omega_i|/\langle|\Omega|\rangle$,\ degree,\ $\log N_g$,\ $\log P_i$,\ $\ell_i/P_i$ \\
 & laboratory & six components of $\mathbf{M}_i$ \\
 & invariant & $\log k_{gg}$,\ $(\mathbf{c}_i\cdot\hat{\mathbf{g}})^2$ \\
global & laboratory & $g_x$,\ $g_y$,\ $g_z$,\ $\log|\bar{\mathbf{g}}|^2$ \\
 & invariant & $\log|\bar{\mathbf{g}}|^2$ \\
edge & both & $\log L_{ij}$,\ $\log(\min\sqrt[3]{|\Omega|}/L_{ij})$,\ $(\log|\Omega_j|-\log|\Omega_i|)^\dagger$,\ $\log|\Gamma_{ij}|$,\ $(\mathbf{c}_i\cdot\mathbf{c}_j)^2$ \\
 & laboratory & three components each of $\hat{\mathbf{u}}^\dagger$ and $\hat{\mathbf{n}}^\dagger$ \\
 & invariant & $(\hat{\mathbf{u}}\cdot\hat{\mathbf{g}})^\dagger$,\ $(\hat{\mathbf{n}}\cdot\hat{\mathbf{g}})^\dagger$,\ $\hat{\mathbf{u}}\cdot\hat{\mathbf{n}}$,\ $\det[\hat{\mathbf{u}},\hat{\mathbf{n}},\hat{\mathbf{g}}]^\ddagger$,\ twelve projections of $\mathbf{M}$ onto $\{\hat{\mathbf{g}},\hat{\mathbf{u}},\hat{\mathbf{n}}\}$ \\
\midrule
\multicolumn{3}{@{}l}{\emph{Elastic energy}} \\
node & both & $\log|\Omega_i|$,\ $|\Omega_i|/\langle|\Omega|\rangle$,\ degree,\ $\log P_i$,\ $\ell_i/P_i$ \\
 & laboratory & six components of $\mathbf{M}_i$ \\
 & invariant & $\mathbf{c}_i\cdot\bar{\mathbf{E}}\mathbf{c}_i$,\ $\mathbf{c}_i\cdot\bar{\mathbf{E}}^2\mathbf{c}_i$ \\
global & laboratory & six components of $\bar{\mathbf{E}}$,\ $\Delta\theta$,\ $\operatorname{tr}\bar{\mathbf{E}}$,\ $|\operatorname{dev}\bar{\mathbf{E}}|$ \\
 & invariant & $\operatorname{tr}\bar{\mathbf{E}}$,\ $\operatorname{tr}\bar{\mathbf{E}}^2$,\ $\operatorname{tr}\bar{\mathbf{E}}^3$,\ $\Delta\theta$ \\
edge & both & $\log L_{ij}$,\ $(\log|\Omega_j|-\log|\Omega_i|)^\dagger$,\ $\log|\Gamma_{ij}|$,\ $(\mathbf{c}_i\cdot\mathbf{c}_j)^2$ \\
 & laboratory & three components each of $\hat{\mathbf{u}}^\dagger$ and $\hat{\mathbf{n}}^\dagger$ \\
 & invariant & $\mathbf{v}\cdot\bar{\mathbf{E}}\mathbf{w}$ for all pairs $\mathbf{v},\mathbf{w}\in\{\hat{\mathbf{u}},\hat{\mathbf{n}},\mathbf{w}\}$ (six columns),\ $\hat{\mathbf{u}}\cdot\hat{\mathbf{n}}$,\ twelve projections of $\mathbf{M}$ onto $\{\hat{\mathbf{u}},\hat{\mathbf{n}},\mathbf{w}\}$ \\
\bottomrule
\end{tabular}
\end{table*}

\section{Model and protocol details}\label{app:models}

\subsection{Training settings}

Table~\ref{tab:training} lists the settings shared by all models. The input columns are standardized to zero mean and unit variance, except for the antisymmetric and the parity-odd columns, which are scaled but not centered. The learning rate of the equivariant network was chosen on the validation set; every other setting is shared. Data augmentation acts on the grain positions, the boundary normals, the applied strain and temperature gradient, and the crystal orientations, and the features are rebuilt from the transformed quantities in every epoch.

\begin{table*}[tbp]
\centering
\caption{Training settings. Values in parentheses apply to the equivariant network.}
\label{tab:training}
\begin{tabular}{l l}
\toprule
Setting & Value \\
\midrule
Optimizer & AdamW, weight decay $10^{-4}$ \\
Learning rate & $3\times10^{-4}$ ($10^{-3}$) \\
Schedule & halved after 10 epochs without validation improvement, minimum $10^{-5}$ \\
Early stopping & 30 epochs without validation improvement, best checkpoint kept \\
Gradient clipping & norm 1 \\
Batch & whole samples up to $5\times10^4$ ($2.5\times10^4$) grains \\
Split & test $20\%$ of samples, validation $10\%$ of the remainder, fixed seeds \\
Runs & one per model, same seed \\
\bottomrule
\end{tabular}
\end{table*}

\subsection{Equivariance test protocol}

In two dimensions, $1{,}500$ test samples are rotated through $24$ angles in steps of $15^\circ$, with and without a preceding reflection. The rotation measure is the variance of the predictions over the $24$ angles rather than the squared difference of~\eqref{eq:audit}; the two agree up to the treatment of the identity element. In three dimensions, $300$ test samples are transformed by six Haar-distributed rotations and by the reflection $\operatorname{diag}(1,1,-1)$, and both measures follow~\eqref{eq:audit} exactly. All equivariance tests are run on CPU with frozen standardization statistics, because the scatter operation of the message-passing layers is not deterministic on the GPU and its jitter would be indistinguishable from a small symmetry violation.

\clearpage
\bibliographystyle{elsarticle-num}\bibliography{references.bib}% common bib file
% NOTE(bib): keep this pointing at the project's actual .bib file
% (sn-bibliography.bib in Overleaf). If you re-export from Mendeley, paste the
% entries INTO sn-bibliography.bib rather than adding an export.bib.
% have yet: Nye1985, Kamitani1997, LiBradt1986, Quey2011, Geuzaine2009, Loshchilov2018 --
% ready-to-paste entries in add_to_sn-bibliography.bib.
%% if required, the content of .bbl file can be included here once bbl is generated
%%\input sn-article.bbl

\end{document}

\maketitle

\section{Full results}\label{supp:results}

\begin{figure*}[!tbp]
\centering
\includegraphics[width=\textwidth,height=0.9\textheight,keepaspectratio]{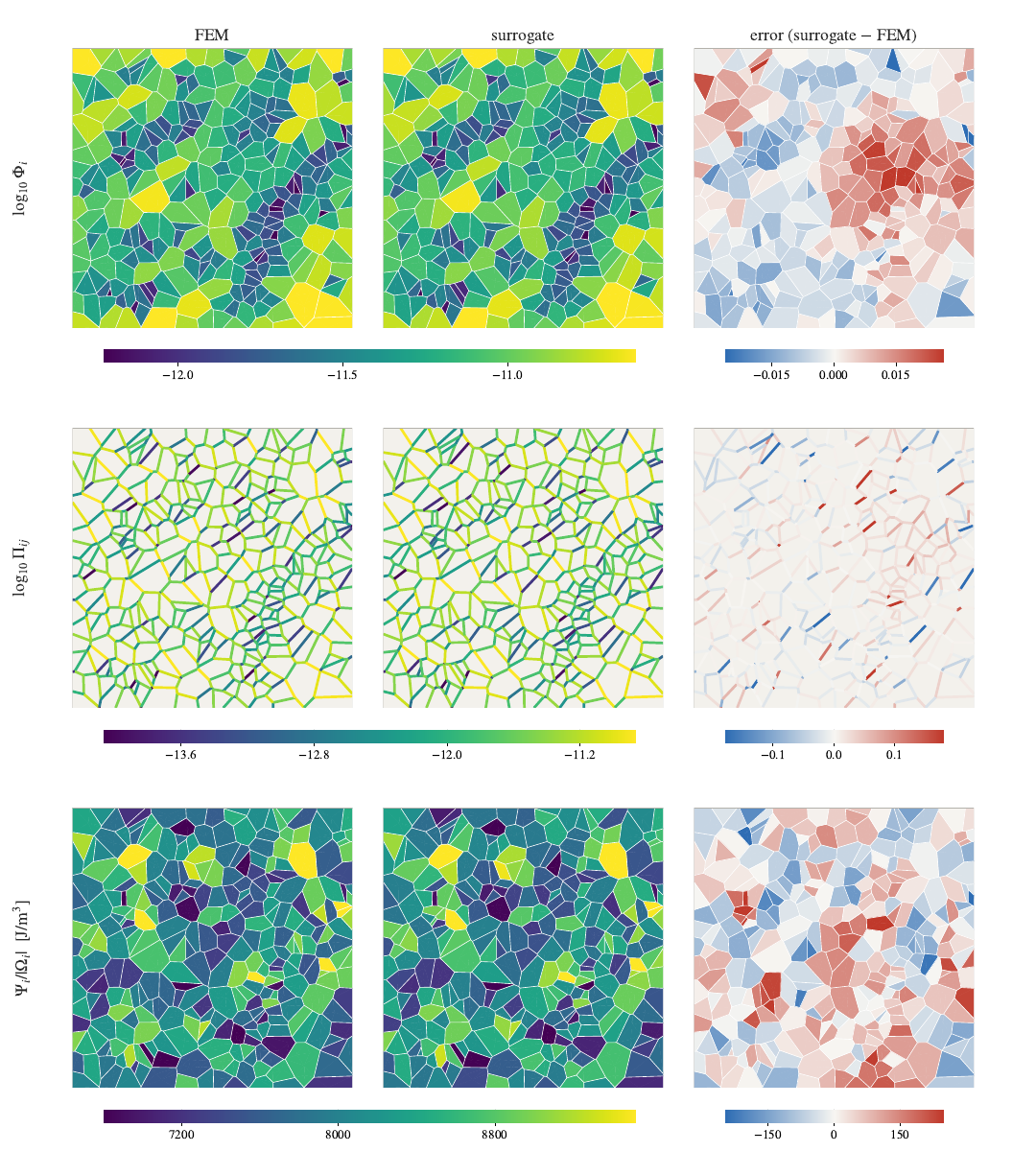}
\caption{Held-out sample of the two-dimensional cubic dataset (the sample of Fig.~1 of the main text; $298$ grains, $833$ boundaries), predicted by the parity GNN. Rows: the three targets; columns: the finite-element reference, the surrogate, and their difference. The reference and the surrogate share one color scale per row, clipped to the $2$nd--$98$th percentile; the error scale is symmetric and clipped to the $98$th percentile of the absolute error. The arrow in the thermal rows marks the direction of the applied temperature gradient $\mathbf{g}$.}
\label{fig:gallery2d-full}
\end{figure*}

\begin{figure*}[!tbp]
\centering
\includegraphics[width=\textwidth]{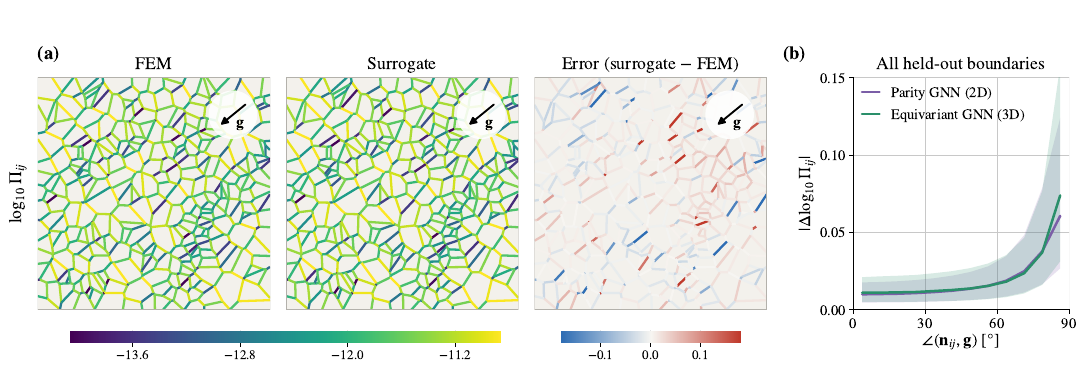}
\caption{(a) A held-out sample of the two-dimensional cubic dataset, predicted by the parity GNN: finite-element ground-truth, the surrogate's response and their difference.  The arrow marks the direction of the applied temperature gradient $\mathbf{g}$. (b) Median absolute error of the exactly symmetric model of each dataset over all held-out boundaries against the angle between the boundary normal $\mathbf{n}_{ij}$ and $\mathbf{g}$, with the interquartile band; at $90^\circ$ the boundary is parallel to $\mathbf{g}$ and the normal flux vanishes. All three targets of the sample in (a) are shown in Fig.~\ref{fig:gallery2d-full}.}
\label{fig:interface-error}
\end{figure*}

\begin{figure*}[!tbp]
\centering
\includegraphics[width=\textwidth,height=0.9\textheight,keepaspectratio]{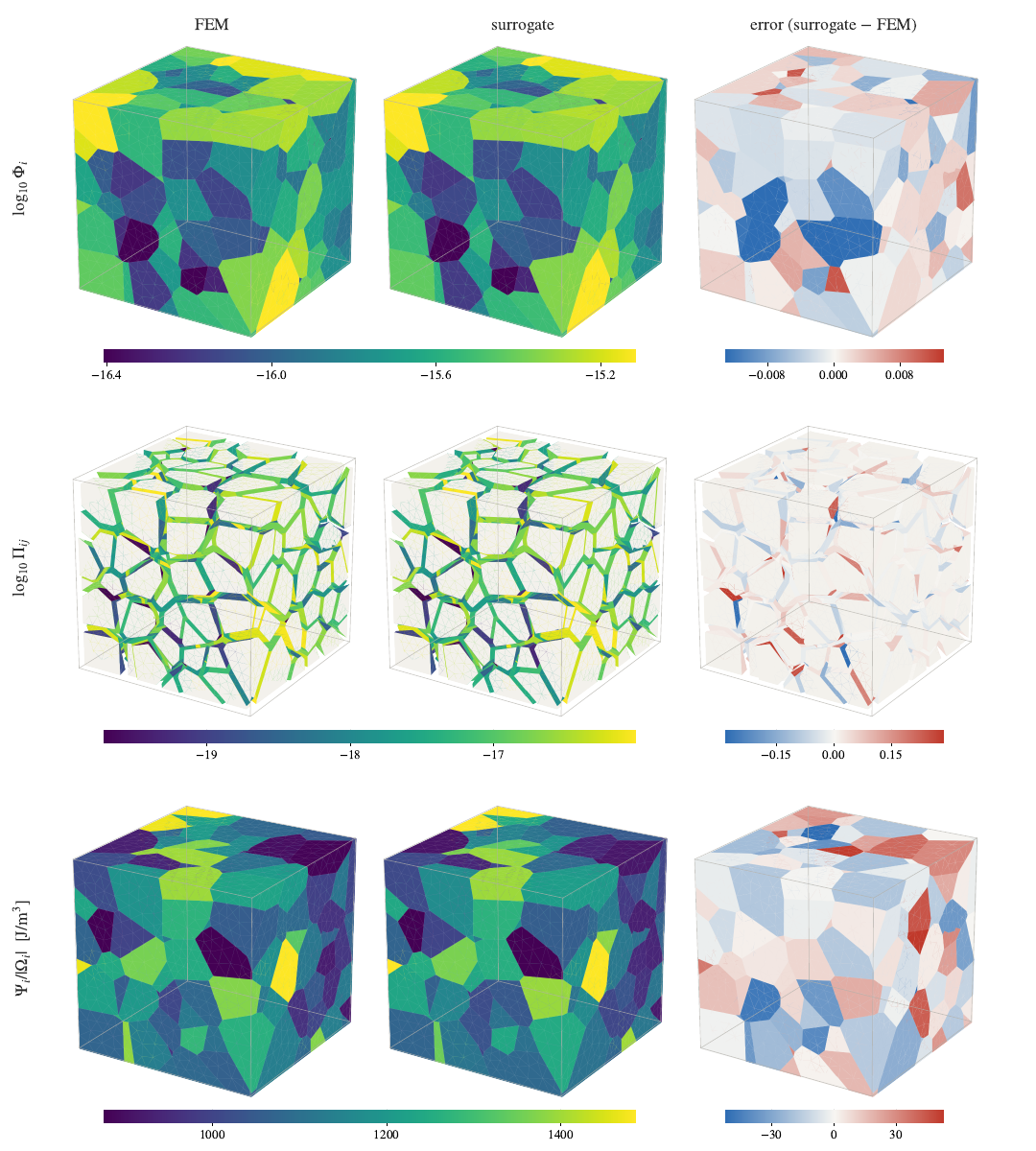}
\caption{Held-out sample of the three-dimensional hexagonal dataset ($225$ grains), predicted by the equivariant GNN; layout and color scales as in Fig.~\ref{fig:gallery2d-full}. Only the surface of the sample is visible; in the interface row the grains are pulled apart for visibility. An interactive version with views into the interior  available at https://nailujj.github.io/SiC-Thermoelasticity-Surrogate/.}
\label{fig:gallery3d}
\end{figure*}

Tables~\ref{tab:arms-cubic-full} and~\ref{tab:arms-threed-full} list every network model of the two datasets on the held-out test sets, including the capacity and ablation runs. Table~\ref{tab:frac} lists the data-efficiency grid of Section~3.3 of the main text. All tables are generated from the evaluation files of the runs. Figures~\ref{fig:gallery2d-full} and~\ref{fig:gallery3d} show one held-out sample of each dataset with the finite-element reference, the prediction of the exactly symmetric model and their difference. Figure~\ref{fig:interface-error} shows where the Kapitza surrogate errs: for the sample of Fig.~\ref{fig:gallery2d-full} and, over all held-out boundaries of both datasets, as a function of the angle between the boundary normal and the applied temperature gradient.

\begin{table*}[tbp]
\centering
\caption{Mean-field estimate, linear floor and network models, 2D cubic SiC, held-out test set. The mean-field estimate is the fitted baseline of Section~2.3 of the main text that every network corrects, the linear floor the best linear model on the full feature set of Section~2.4 of the main text. $R^2$ pooled over all test grains or boundaries and $R^2_{\mathrm{within}}$ within samples (Section~2.6.1 of the main text); rot/mir: equivariance test (Section~2.6.2 of the main text), 0 = exact, -- = not tested; the mean-field estimates depend on invariants only. params: trainable parameters of the networks, number of fitted coefficients of the linear models. The energy is listed per grain in joules and as the density.}
\label{tab:arms-cubic-full}
\footnotesize
\begin{tabular}{@{}lccccccr@{}}
\toprule
model & $R^2$ & $R^2_{\mathrm{within}}$ & MSE & MAE & rot & mir & params \\
\midrule
\multicolumn{8}{@{}l}{\emph{$\Phi_i$, thermal dissipation (natural log)}} \\
mean-field estimate & 0.9143 & 0.7587 & 0.208479 & 0.3274 & 0 & 0 & 2 \\
linear floor & 0.9794 & 0.9405 & 0.050023 & 0.1514 & -- & -- & 60 \\
lab frame & 0.9995 & 0.9986 & 0.001181 & 0.0257 & 18 & 0.36 & 629k \\
lab frame + augmentation & 0.9997 & 0.9991 & 0.000792 & 0.0210 & 0.23 & 0.43 & 629k \\
invariant frame & 0.9997 & 0.9993 & 0.000653 & 0.0189 & 0 & 0.015 & 629k \\
parity GNN & 0.9998 & 0.9995 & 0.000446 & 0.0156 & 0 & 0 & 540k \\
\multicolumn{8}{@{}l}{\emph{$\Pi_{ij}$, Kapitza dissipation (natural log)}} \\
mean-field estimate & 0.6741 & 0.5926 & 1.743960 & 0.8082 & 0 & 0 & 3 \\
linear floor & 0.7759 & 0.7072 & 1.199260 & 0.5873 & -- & -- & 28 \\
lab frame & 0.9800 & 0.9739 & 0.106861 & 0.1285 & 0.4 & 0.65 & 662k \\
lab frame + augmentation & 0.9735 & 0.9653 & 0.141898 & 0.1585 & 0.23 & 0.32 & 662k \\
invariant frame & 0.9890 & 0.9856 & 0.058757 & 0.0853 & 0 & 0.023 & 662k \\
parity GNN & 0.9905 & 0.9876 & 0.050637 & 0.0733 & 0 & 0 & 568k \\
\multicolumn{8}{@{}l}{\emph{$\Psi_i$, elastic energy per grain [J]}} \\
mean-field estimate & 0.9953 & 0.9836 & $1.42\times10^{-19}$ & $1.82\times10^{-10}$ & 0 & 0 & 2 \\
linear floor & 0.9957 & 0.9840 & $1.32\times10^{-19}$ & $1.67\times10^{-10}$ & -- & -- & 88 \\
lab frame & 0.9998 & 0.9994 & $5.11\times10^{-21}$ & $3.40\times10^{-11}$ & 0.84 & 0.58 & 630k \\
lab frame + augmentation & 0.9998 & 0.9994 & $4.77\times10^{-21}$ & $3.40\times10^{-11}$ & 0.17 & 0.39 & 630k \\
invariant frame & 0.9999 & 0.9995 & $3.93\times10^{-21}$ & $3.02\times10^{-11}$ & 0 & 0.59 & 630k \\
parity GNN & 0.9999 & 0.9996 & $3.52\times10^{-21}$ & $2.89\times10^{-11}$ & 0 & 0 & 541k \\
orientation ablated & 0.9957 & 0.9839 & $1.32\times10^{-19}$ & $1.69\times10^{-10}$ & 0.00014 & 0.00022 & 630k \\
\multicolumn{8}{@{}l}{\emph{$\Psi_i/|\Omega_i|$, elastic energy density [J/m$^3$]}} \\
mean-field estimate & 0.9926 & -0.0007 & 191616 & 299.8 & 0 & 0 & 2 \\
linear floor & 0.9931 & 0.0168 & 177673 & 278.0 & -- & -- & 88 \\
lab frame & 0.9997 & 0.9580 & 7803 & 58.6 & 0.84 & 0.58 & 630k \\
lab frame + augmentation & 0.9997 & 0.9578 & 7819 & 58.9 & 0.17 & 0.39 & 630k \\
invariant frame & 0.9998 & 0.9664 & 6248 & 52.3 & 0 & 0.59 & 630k \\
parity GNN & 0.9998 & 0.9692 & 5769 & 50.2 & 0 & 0 & 541k \\
orientation ablated & 0.9930 & 0.0000 & 180591 & 281.0 & 0.00014 & 0.00022 & 630k \\
\bottomrule
\end{tabular}
\end{table*}

\begin{table*}[tbp]
\centering
\caption{Mean-field estimate, linear floor and network models, 3D hexagonal SiC, held-out test set. The mean-field estimate is the fitted baseline of Section~2.3 of the main text that every network corrects, the linear floor the best linear model on the full feature set of Section~2.4 of the main text. $R^2$ pooled over all test grains or boundaries and $R^2_{\mathrm{within}}$ within samples (Section~2.6.1 of the main text); rot/mir: equivariance test (Section~2.6.2 of the main text), 0 = exact, -- = not tested; the mean-field estimates depend on invariants only. params: trainable parameters of the networks, number of fitted coefficients of the linear models. The energy is listed per grain in joules and as the density.}
\label{tab:arms-threed-full}
\footnotesize
\begin{tabular}{@{}lccccccr@{}}
\toprule
model & $R^2$ & $R^2_{\mathrm{within}}$ & MSE & MAE & rot & mir & params \\
\midrule
\multicolumn{8}{@{}l}{\emph{$\Phi_i$, thermal dissipation (natural log)}} \\
mean-field estimate & 0.9132 & 0.7447 & 0.114117 & 0.2769 & 0 & 0 & 2 \\
linear floor & 0.9826 & 0.9481 & 0.022905 & 0.1130 & -- & -- & 76 \\
lab frame & 0.9990 & 0.9972 & 0.001255 & 0.0266 & 11 & 0.5 & 631k \\
lab frame + augmentation & 0.9992 & 0.9976 & 0.001076 & 0.0246 & 0.41 & 0.39 & 631k \\
invariant frame & 0.9996 & 0.9988 & 0.000520 & 0.0167 & 0 & 0.018 & 631k \\
equivariant GNN & 0.9999 & 0.9996 & 0.000172 & 0.0089 & 0 & 0 & 797k \\
\multicolumn{8}{@{}l}{\emph{$\Pi_{ij}$, Kapitza dissipation (natural log)}} \\
mean-field estimate & 0.7670 & 0.7316 & 1.236490 & 0.7741 & 0 & 0 & 3 \\
linear floor & 0.8606 & 0.8379 & 0.739757 & 0.5636 & -- & -- & 32 \\
lab frame & 0.9217 & 0.9090 & 0.415385 & 0.3495 & 0.51 & 0.4 & 663k \\
lab frame + augmentation & 0.9228 & 0.9102 & 0.409956 & 0.3488 & 0.33 & 0.32 & 663k \\
invariant frame & 0.9767 & 0.9729 & 0.123515 & 0.1803 & 0 & 0.005 & 664k \\
equivariant GNN & 0.9902 & 0.9886 & 0.051829 & 0.1037 & 0 & 0 & 843k \\
\multicolumn{8}{@{}l}{\emph{$\Psi_i$, elastic energy per grain [J]}} \\
mean-field estimate & 0.9920 & 0.9868 & $1.50\times10^{-29}$ & $2.32\times10^{-15}$ & 0 & 0 & 2 \\
linear floor & 0.9978 & 0.9921 & $4.05\times10^{-30}$ & $1.19\times10^{-15}$ & -- & -- & 108 \\
lab frame & 0.9997 & 0.9987 & $6.53\times10^{-31}$ & $4.92\times10^{-16}$ & 0.66 & 0.44 & 631k \\
lab frame + augmentation & 0.9997 & 0.9990 & $5.19\times10^{-31}$ & $4.37\times10^{-16}$ & 0.19 & 0.17 & 631k \\
invariant frame & 0.9996 & 0.9987 & $6.87\times10^{-31}$ & $5.05\times10^{-16}$ & 0 & 0.045 & 632k \\
equivariant GNN & 1.0000 & 0.9999 & $7.08\times10^{-32}$ & $1.62\times10^{-16}$ & 0 & 0 & 780k \\
lab frame, $H=192$, $L=6$ & 0.9997 & 0.9988 & $6.04\times10^{-31}$ & $4.69\times10^{-16}$ & -- & -- & 1.67M \\
lab frame + augmentation, $H=192$, $L=6$ & 0.9998 & 0.9993 & $3.51\times10^{-31}$ & $3.63\times10^{-16}$ & -- & -- & 1.67M \\
invariant frame, $H=192$, $L=6$ & 0.9997 & 0.9988 & $6.13\times10^{-31}$ & $4.75\times10^{-16}$ & -- & -- & 1.67M \\
orientation ablated & 0.9974 & 0.9907 & $4.79\times10^{-30}$ & $1.27\times10^{-15}$ & -- & -- & 629k \\
\multicolumn{8}{@{}l}{\emph{$\Psi_i/|\Omega_i|$, elastic energy density [J/m$^3$]}} \\
mean-field estimate & 0.9882 & -0.0180 & 500167 & 533.8 & 0 & 0 & 2 \\
linear floor & 0.9963 & 0.0756 & 155981 & 283.5 & -- & -- & 108 \\
lab frame & 0.9994 & 0.8429 & 26666 & 118.9 & 0.66 & 0.44 & 631k \\
lab frame + augmentation & 0.9995 & 0.8749 & 21156 & 105.5 & 0.19 & 0.17 & 631k \\
invariant frame & 0.9993 & 0.8331 & 28214 & 121.9 & 0 & 0.045 & 632k \\
equivariant GNN & 0.9999 & 0.9813 & 3176 & 40.0 & 0 & 0 & 780k \\
lab frame, $H=192$, $L=6$ & 0.9994 & 0.8555 & 24631 & 113.3 & -- & -- & 1.67M \\
lab frame + augmentation, $H=192$, $L=6$ & 0.9996 & 0.9121 & 14908 & 88.4 & -- & -- & 1.67M \\
invariant frame, $H=192$, $L=6$ & 0.9994 & 0.8500 & 25389 & 115.0 & -- & -- & 1.67M \\
orientation ablated & 0.9960 & -0.0006 & 169376 & 297.5 & -- & -- & 629k \\
\bottomrule
\end{tabular}
\end{table*}

\begin{table*}[tbp]
\centering
\caption{Data efficiency: held-out within-$R^2$ against the fraction of training samples. The subsets are nested and shared by all strategies. The augmented 3D energy model stalls early on all three subsets under the fixed learning-rate schedule (its validation loss plateaus within the first few hundred epochs and the plateau rule reduces the learning rate to its minimum), which we count as part of the cost of augmentation under the frozen protocol.}
\label{tab:frac}
\footnotesize
\begin{tabular}{@{}llcccc@{}}
\toprule
target & model & 5\,\% & 15\,\% & 50\,\% & 100\,\% \\
\midrule
\multicolumn{6}{@{}l}{\emph{2D cubic}} \\
$\Phi_i$ & lab frame & 0.9868 & 0.9968 & 0.9982 & 0.9986 \\
$\Phi_i$ & lab frame + augmentation & 0.9057 & 0.9936 & 0.9986 & 0.9991 \\
$\Phi_i$ & invariant frame & 0.9928 & 0.9963 & 0.9990 & 0.9993 \\
$\Phi_i$ & parity GNN & 0.9967 & 0.9983 & 0.9993 & 0.9995 \\
$\Pi_{ij}$ & lab frame & 0.7239 & 0.9194 & 0.9585 & 0.9739 \\
$\Pi_{ij}$ & lab frame + augmentation & 0.7225 & 0.7280 & 0.9533 & 0.9653 \\
$\Pi_{ij}$ & invariant frame & 0.9465 & 0.9693 & 0.9808 & 0.9856 \\
$\Pi_{ij}$ & parity GNN & 0.9454 & 0.9714 & 0.9817 & 0.9876 \\
$\Psi_i/|\Omega_i|$ & lab frame & 0.0507 & 0.9085 & 0.9491 & 0.9580 \\
$\Psi_i/|\Omega_i|$ & lab frame + augmentation & 0.7593 & 0.9340 & 0.9548 & 0.9578 \\
$\Psi_i/|\Omega_i|$ & invariant frame & 0.8918 & 0.9353 & 0.9590 & 0.9664 \\
$\Psi_i/|\Omega_i|$ & parity GNN & 0.8888 & 0.9363 & 0.9615 & 0.9692 \\
\multicolumn{6}{@{}l}{\emph{3D hexagonal}} \\
$\Phi_i$ & lab frame & 0.9232 & 0.9245 & 0.9957 & 0.9972 \\
$\Phi_i$ & lab frame + augmentation & 0.9246 & 0.9251 & 0.9953 & 0.9976 \\
$\Phi_i$ & invariant frame & 0.9936 & 0.9962 & 0.9982 & 0.9988 \\
$\Phi_i$ & equivariant GNN & 0.9976 & 0.9990 & 0.9995 & 0.9996 \\
$\Pi_{ij}$ & lab frame & 0.8277 & 0.8519 & 0.8855 & 0.9090 \\
$\Pi_{ij}$ & lab frame + augmentation & 0.8584 & 0.8891 & 0.8997 & 0.9102 \\
$\Pi_{ij}$ & invariant frame & 0.9480 & 0.9594 & 0.9696 & 0.9729 \\
$\Pi_{ij}$ & equivariant GNN & 0.8914 & 0.9596 & 0.9841 & 0.9886 \\
$\Psi_i/|\Omega_i|$ & lab frame & -0.0053 & 0.1108 & 0.7758 & 0.8429 \\
$\Psi_i/|\Omega_i|$ & lab frame + augmentation & -0.0030 & 0.1297 & 0.1400 & 0.8749 \\
$\Psi_i/|\Omega_i|$ & invariant frame & 0.6458 & 0.6960 & 0.7617 & 0.8331 \\
$\Psi_i/|\Omega_i|$ & equivariant GNN & 0.8918 & 0.9492 & 0.9744 & 0.9813 \\
\bottomrule
\end{tabular}
\end{table*}

\section{Distribution of the tensor error}\label{supp:tensors}

This section breaks down the mean relative Frobenius error $\varepsilon_s$ of the effective tensors (Eq.~(31) and Section~3.4 of the main text) by tensor component. We characterize the distribution of error among tensor components by computing mean absolute errors (MAE) for different component subgroups. Specifically, we consider the following physically-motivated component subgroups for stiffness: normal diagonal, normal-normal coupling, shear diagonal, normal-shear coupling, and (in 3D) shear-shear coupling. For thermal conductivity, we consider only diagonal and off-diagonal subgroups. For each subgroup, we first compute the MAE of every independent component over the test set, counting each symmetric pair once. The subgroup MAE is the plain average of these component MAEs.  

We quantify subgroup percent contributions to the mean relative
  Frobenius error as,
  \begin{equation}
    p_g = 100 \times
    \frac{\displaystyle\sum_s \varepsilon_s\,
      \frac{\lVert\Delta\mathbf{T}_{s,g}\rVert_F^2}
           {\lVert\Delta\mathbf{T}_s\rVert_F^2}}
         {\displaystyle\sum_s \varepsilon_s},
    \label{eq:subgroup_error_share}
  \end{equation}
  where $\Delta\mathbf{T}_s =
  \widehat{\mathbf{T}}_s-\mathbf{T}^{\mathrm{FEM}}_s$,
  and $\Delta\mathbf{T}_{s,g}$ retains only the entries belonging
  to subgroup $g$, with all other entries set to zero.

\begin{figure*}[!tbp]
\centering
\includegraphics[width=\textwidth,height=0.9\textheight,keepaspectratio]{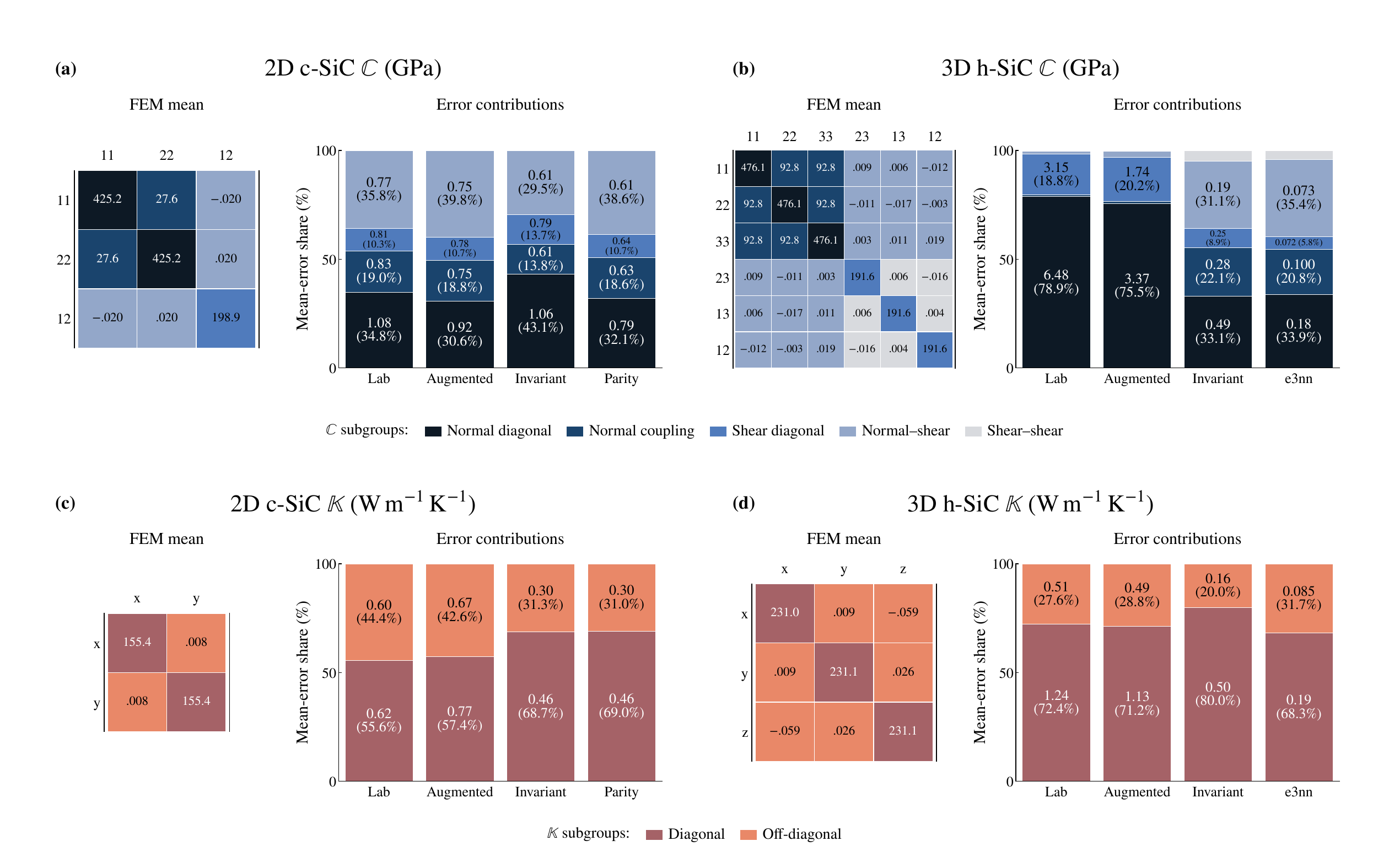}
\caption{FEM mean tensors and subgroup contributions to the mean relative Frobenius error for (a) 2D c-SiC stiffness, (b) 3D h-SiC
  stiffness, (c) 2D c-SiC thermal conductivity, and (d) 3D h-SiC thermal conductivity. Matrices show componentwise FEM means (in the indicated units) over the test set, with entries color-coded according to their subgroup. Stiffness matrices are displayed in Voigt notation, while thermal conductivity matrices are displayed in Cartesian form. Error contributions are represented as stacked bars, with segment heights indicating each subgroup's percentage contribution to the mean relative Frobenius error. Segments are annotated, when space permits, with the corresponding subgroup MAE (in the indicated units) followed by its percentage contribution in parentheses. Note that two segments can have similar subgroup MAE values but different percent contributions, because subgroups can differ in the number of components.}
\label{fig:tensor_components}
\end{figure*}

Figure~\ref{fig:tensor_components} demonstrates how different tensor component subgroups contribute to the mean relative Frobenius error. The mean FEM tensors are dominated by diagonal entries, with normal-normal stiffness coupling providing the only substantial off-diagonal means; all other off-diagonal components means are near-zero. Nevertheless, these weaker coupling components can contribute substantially to the mean relative tensor error. In part, this reflects the Frobenius norm's equal weighting of matrix entries: off-diagonal subgroups typically contribute more terms, including both entries of symmetric pairs. More importantly, it is a reflection of the accuracy of our models. Because the diagonal components carry the dominant response, achieving low tensor errors requires reducing their MAEs. For sufficiently accurate models, diagonal component errors are small enough to be comparable to those of weaker coupling components, which remain less-well resolved (relative to their own magnitudes) and can thus account for a substantial fraction of the residual tensor error. 

